# Quantum Computing of Ground- and Excited-State Electronic Properties of Donor–Acceptor Organic Photovoltaic Materials Using VQE and qEOM

Nambury Surendra Babu
Department of Chemistry, College of Natural and Mathematical Sciences
University of Dodoma, Dodoma, Tanzania
Email: nambury@udom.ac.tz

## Abstract

We report a quantum-computing simulation of ground- and excited-state properties of a donor-acceptor organic photovoltaic model based on 3-methylthiophene (P3MT), benzo[c][1,2,5]oxadiazole (BzOx), and 4,7-bis(thienyl)benzo[c][1,2,5]oxadiazole (T-BzOx-T) as a donor-acceptor-donor (D-A-D) repeat-unit proxy. Hartree-Fock calculations with the STO-3G basis were used to construct a two-electron/two-orbital (2e,2o) active space containing the HOMO and LUMO. The fermionic Hamiltonian was mapped using the ParityMapper with two-qubit symmetry reduction. Ground-state energies were obtained with a UCCSD-based variational quantum eigensolver (VQE), and low-lying excitation energies with quantum Equation-of-Motion (qEOM). VQE energies agree with exact diagonalization of identical reduced Hamiltonians within 0.000231 mHartree for the D-A-D system. The lowest singlet excitation energy decreases from 4.7262 eV for P3MT to 3.0362 eV for BzOx and 2.9778 eV for T-BzOx-T, corresponding to a red shift from about 262 to 416 nm. The D-A-D system has a larger ground-state dipole moment (3.3770 D), lower ionization potential (4.7655 eV), and lower triplet excitation energy (2.0171 eV) than the isolated donor. Expanding the active space from (2e,2o) to (4e,4o) lowers the D-A-D ground-state energy by about 2.0 mHartree (0.055 eV). A Scharber-model workflow gives an estimated open-circuit voltage of 2.42 V, treated only as a molecular-level methodological estimate. Runtime benchmarking shows that statevector VQE is about three times slower than exact diagonalization at two qubits and about 73 times slower at six qubits; therefore, no quantum advantage is claimed. The study provides a reproducible workflow linking molecular electronic structure, excited-state spectroscopy, and photovoltaic descriptors, while identifying active-space, basis-set, and solid-state limitations for quantitative materials prediction.

**Keywords:** *variational quantum eigensolver, organic solar cells, donor-acceptor copolymers, qEOM, P3HT, benzo[c][1,2,5]oxadiazole, Qiskit, UCCSD, active space, qubit mapping*

## 1. Introduction

Organic photovoltaic (OPV) devices have attracted sustained interest as a route to lightweight, flexible, and potentially low-cost solar-energy conversion [1–5]. Their performance depends strongly on the electronic structure of the donor–acceptor (D–A) active layer. Frontier-level offsets influence charge-transfer energetics and the open-circuit voltage, while the lowest optically allowed excitation determines the onset of absorption and therefore the spectral region that can contribute to photocurrent [4,5]. A central challenge is to describe electron correlation and charge-transfer excited states accurately as the conjugated molecular size increases [6,7].

Quantum computing provides an alternative framework for molecular electronic-structure simulation in which a many-electron Hamiltonian is encoded into qubits and solved with quantum algorithms [8,9]. The early quantum-phase-estimation proposal of Aspuru-Guzik et al. demonstrated the potential of quantum processors for molecular-energy calculations [10]. The Variational Quantum Eigen solver (VQE) subsequently provided a hybrid quantum–classical route to ground-state energies [11], while quantum Equation-of-Motion (qEOM) methods extend the framework to excitation energies [12]. For near-term quantum chemistry, the principal methodological questions are not simply whether a small Hamiltonian can be solved, but how active-space truncation, ansatz design, qubit reduction, excited-state treatment, and classical optimization affect the physical information that can be extracted.

Poly(3-hexylthiophene) (P3HT) is a widely studied conjugated polymer donor in OPV research [13–16]. Donor–acceptor copolymers incorporating electron-deficient heteroaromatic units such as benzothiadiazole and benzofurazan are designed to reduce the optical gap through enhanced donor–acceptor electronic coupling and intramolecular charge-transfer character [17–23]. Such gap reduction is an important molecular-design strategy for extending absorption toward longer wavelengths. In the present study, P3MT is used as a compact donor proxy for P3HT, while benzo[c][1,2,5]oxadiazole represents the electron-deficient acceptor.

The objective of this work is to establish and benchmark an end-to-end quantum-computing workflow for an OPV-relevant donor–acceptor molecular system. The workflow starts from molecular structures generated from SMILES and proceeds through Hartree–Fock electronic structure, active-space reduction, fermion-to-qubit mapping, VQE ground-state optimization, qEOM excited-state calculations, and extraction of photovoltaic-relevant descriptors. A second objective is to quantify the effect of active-space expansion and to benchmark VQE against classical exact diagonalization for the same reduced Hamiltonian. The study is therefore positioned as a proof-of-method investigation rather than a demonstration of quantum advantage.

Three molecular models are considered: (i) 3-methylthiophene (P3MT) as the donor proxy, (ii) benzo[c][1,2,5]oxadiazole (BzOx, benzofurazan) as the acceptor, and (iii) 4,7-bis(thienyl)benzo[c][1,2,5]oxadiazole (T-BzOx-T) as a D–A–D repeat-unit proxy. The full STO-3G molecular-orbital spaces contain 27, 66, and 125 spatial orbitals, respectively. Primary calculations use a (2e,2o) HOMO/LUMO active space and two qubits after Parity mapping with two-qubit symmetry reduction; the D–A–D system is additionally examined in a (4e,4o) active space requiring six qubits.

The remainder of the paper is organized as follows. Section 2 presents the theoretical framework, including the second-quantized Hamiltonian, Hartree–Fock reference, active-space reduction, UCCSD, VQE, fermion-to-qubit mappings, qEOM, and derived electronic properties. Section 3 describes the computational methodology and software environment. Sections 4–6 present the ground-state, excited-state, and photovoltaic-relevant results, respectively. Section 7 analyzes active-space scaling and quantum-versus-classical runtime. Section 8 discusses the physical interpretation, limitations, and future directions, and Section 9 summarizes the conclusions.

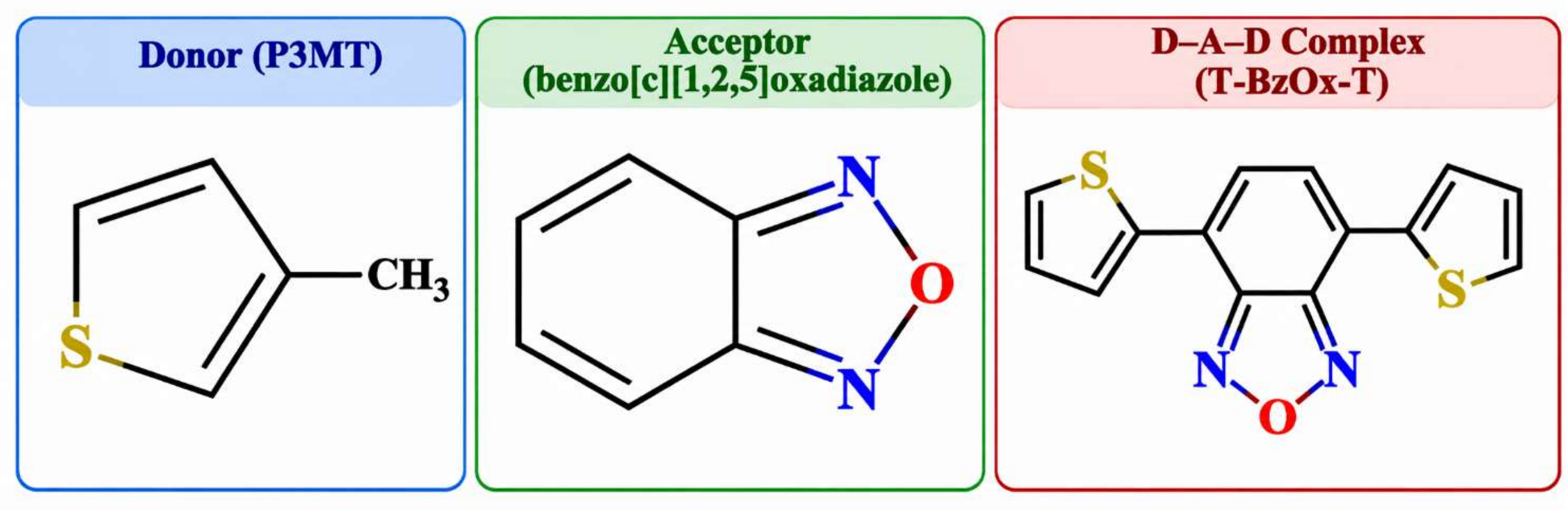

Figure 1. Molecular structures of (a) donor: P3MT monomer [3-methylthiophene, used as a compact P3HT donor proxy], (b) acceptor: benzo[c][1,2,5]oxadiazole (benzofurazan, BzOx), and (c) D–A–D complex: 4,7-bis(thienyl)benzo[c][1,2,5]oxadiazole (T-BzOx-T). Structures were generated from SMILES using RDKit and optimized with the MMFF94 force field [27].

# 2. Theoretical Background and Mathematical Framework

## 2.1 The Electronic Schrödinger Equation

Within the Born-Oppenheimer approximation [25,28], the electronic Hamiltonian for a molecule with N electrons and M nuclei is:

$$\hat{H}|\Psi\rangle = E|\Psi\rangle \tag{2.1}$$

where the molecular electronic Hamiltonian in atomic units is:

$$\hat{H} = -\frac{1}{2}\sum_{i}\nabla_i^2 - \sum_{iA}\frac{Z_A}{r_{iA}} + \frac{1}{2}\sum_{i\neq j}\frac{1}{r_{ij}} + \frac{1}{2}\sum_{A\neq B}\frac{Z_A Z_B}{R_{AB}} \tag{2.2}$$

where $\hat{H}$ is the electronic Hamiltonian operator; indices i, j run over the N electrons and A, B run over the M nuclei; $\mathbf{Z_A}$ is the atomic number (nuclear charge, i.e. number of protons) of nucleus A; $\mathbf{r_{iA}} = |r_i - R_A|$ is the electron-nucleus distance between electron i and nucleus A; $\mathbf{r_{ij}} = |r_i - r_j|$ is the interelectronic distance between electrons i and j; and $\mathbf{R_{AB}} = |R_A - R_B|$ is the internuclear distance between nuclei A and B. All quantities are in atomic units (a.u.), in which $\hbar = m_e = e = 1/(4\pi\varepsilon_0) = 1$. For the P3HT/BzOx system the relevant nuclear charges are: H (Z=1), C (Z=6), N (Z=7), O (Z=8), S (Z=16). The four terms represent, respectively: the electron kinetic energy operator ($-\frac{1}{2}\nabla_i^2$), the electron-nuclear Coulomb attraction ($-Z_A/r_{iA}$), the electron-electron repulsion ($+1/r_{ij}$), and the nuclear-nuclear repulsion ($+Z_A Z_B/R_{AB}$). Solving this eigenvalue problem exactly constitutes the Full Configuration Interaction (FCI) problem, which scales exponentially with system size and is intractable for all but the smallest molecules [28,29].

## 2.2 Second Quantization

For quantum computing purposes, the Hamiltonian is most naturally expressed in second-quantized form using a set of molecular spin-orbital basis functions $\{\varphi_p\}$ [29,30]:

$$\hat{H} = \sum_{pq} h_{pq} a_p^\dagger a_q + \frac{1}{2} \sum_{pqrs} g_{pqrs} a_p^\dagger a_q^\dagger a_r a_s \tag{2.3}$$

where **p, q, r, s** are general spin-orbital indices; $\mathbf{h_{pq}}$ are the one-electron integrals encoding kinetic energy and electron-nuclear attraction (Eq. 2.5); $\mathbf{g_{pqrs}}$ are the two-electron repulsion integrals in physicists’ notation (Eq. 2.6); and $\mathbf{a^\dagger_p}$ / $\mathbf{a_p}$ are the fermionic creation and annihilation operators for spin-orbital p, satisfying the canonical anti-commutation relations:

$$\{a_p, a_q^\dagger\} = \delta_{pq}, \qquad \{a_p, a_q\} = \{a_p^\dagger, a_q^\dagger\} = 0 \tag{2.4}$$

where $\delta_{pq}$ is the Kronecker delta. The anti-commutation relations ensure that the many-electron wavefunction is antisymmetric under exchange of any two electrons, in accordance with the Pauli exclusion principle [29]. The one-electron integrals $h_{pq}$ encode kinetic energy and electron-nuclear attraction:

$$h_{pq} = \int \phi_p^*(r) \left( -\frac{1}{2} \nabla^2 - \sum_A \frac{Z_A}{|r - R_A|} \right) \phi_q(r) dr \tag{2.5}$$

where $\varphi_p(r)$ and $\varphi_q(r)$ are molecular spin-orbital basis functions, r is the electron coordinate, $R_A$ is the position of nucleus A, and $Z_A$ is its atomic number (nuclear charge). The two-electron integrals $g_{pqrs}$ encode electron-electron repulsion in the physicists’ (Mulliken) notation:

$$g_{pqrs} = \iint \phi_p^*(r_1) \phi_q^*(r_2) \frac{1}{r_{12}} \phi_r(r_1) \phi_s(r_2) dr_1 dr_2 \tag{2.6}$$

where $r_1$ and $r_2$ are the coordinates of electrons 1 and 2 respectively, and $r_{12} = |r_1 - r_2|$ is the interelectronic distance. Both integral sets are computed classically by the PySCF driver [31] in the molecular orbital (MO) basis and passed to the Qiskit active-space Hamiltonian.

## 2.3 Hartree-Fock Reference State

The Hartree-Fock (HF) method provides the reference state $|\Phi_0\rangle$ from which the correlated ansatz is built [25,28]. The HF wavefunction is a single Slater determinant of occupied spin-orbitals, and the HF energy is:

$$E_{HF} = \langle \Phi_0 | \hat{H} | \Phi_0 \rangle = \sum_i h_{ii} + \frac{1}{2} \sum_{ij} (J_{ij} - K_{ij}) \tag{2.7}$$

where $|\Phi_0\rangle$ is the HF reference Slater determinant; $h_{ii}$ is the one-electron integral for occupied orbital i (Eq. 2.5); $\mathbf{J_{ij}} = \langle ij|ij\rangle$ is the Coulomb integral describing the classical repulsion between the charge distributions of orbitals i and j; and $\mathbf{K_{ij}} = \langle ij|ji\rangle$ is the exchange integral arising from the antisymmetry requirement with no classical analogue [25]. The HF molecular orbitals are obtained by solving the Roothaan-Hall equations [25] iteratively (the self-consistent field, SCF, procedure):

$$FC = SC\varepsilon \tag{2.8}$$

where **F** is the Fock matrix ($F_{pq} = h_{pq} + \sum_i (2J_{pqi} - K_{pqi})$); **C** is the matrix of molecular orbital (MO) expansion coefficients over the atomic orbital (AO) basis; **S** is the AO overlap matrix ($S_{pq} = \langle \varphi_p|\varphi_q \rangle$); and **ε** is the diagonal matrix of orbital energies. The Fock operator in coordinate space is:

$$f(r) = h(r) + Sj [Jj(r) - Kj(r)] \tag{2.9}$$

where **h(r)** is the one-electron core Hamiltonian (kinetic + nuclear attraction); $\mathbf{J_j(r)} = \int |\varphi_j(r')|^2/|r-r'| \, dr'$ is the Coulomb operator for occupied orbital j (classical electrostatic repulsion); and $\mathbf{K_j(r)}$ is the non-local exchange operator defined by its action $K_j(r)\varphi_i(r) = \varphi_j(r)\int \varphi_j^*(r')\varphi_i(r')/|r-r'| \, dr'$. In this work, PySCF [31] solves the HF equations with the STO-3G minimal Gaussian basis set [25], providing the molecular orbital energies $\varepsilon_p$, coefficients C, and the one- and two-electron integrals required by the quantum solver. The Koopmans’ theorem approximation [32] relates orbital energies to ionisation potentials and electron affinities:

$$IP \approx -\varepsilon_{HOMO}, \qquad EA \approx -\varepsilon_{LUMO} \tag{2.10}$$

where $\boldsymbol{\varepsilon}_{\mathbf{HOMO}}$ and $\boldsymbol{\varepsilon}_{\mathbf{LUMO}}$ are the HF orbital energies of the highest occupied and lowest unoccupied molecular orbitals, respectively. Koopmans’ theorem is an approximation that neglects orbital relaxation upon ionisation; more accurate IP and EA values are obtained by the ΔSCF method used in this work (Eqs. 2.29–2.30).

## 2.4 Active-Space Reduction

The full electronic Hilbert space associated with M spin-orbitals has dimension $2^M$. To make the quantum problem tractable, the molecular orbitals are partitioned into frozen occupied orbitals, active orbitals, and frozen virtual orbitals [33,34]. The effective active-space Hamiltonian contains the correlated contribution from the active orbitals together with a constant frozen-core energy.

$$H_{\text{AS}} = P_{\text{AS}} H P_{\text{AS}} + E_{\text{frozen}} \tag{2.11}$$

Here $P_{AS}$ is the projector onto the active orbital subspace, $H_{AS}$ is the effective active-space Hamiltonian passed to the quantum solver, and $E_{frozen}$ is the constant contribution from doubly occupied frozen orbitals evaluated at the Hartree–Fock level. In this work, the primary active space contains the HOMO and LUMO, corresponding to 2 electrons in 2 spatial orbitals, or 4 spin-orbitals, and is generated using Qiskit Nature’s ActiveSpaceTransformer [35]. Before symmetry reduction, the unrestricted Fock-space dimension of these four spin-orbitals is $2^4 = 16$; within the fixed two-electron sector there are $C(4,2) = 6$ Slater determinants. After Parity mapping and two-qubit symmetry reduction, the computational problem is represented by two qubits and therefore has a reduced qubit Hilbert-space dimension of $2^2 = 4$. The distinction between the original active Fock space and the reduced qubit representation is important for interpreting the active-space construction. The corresponding transformation is illustrated in Figure 2.

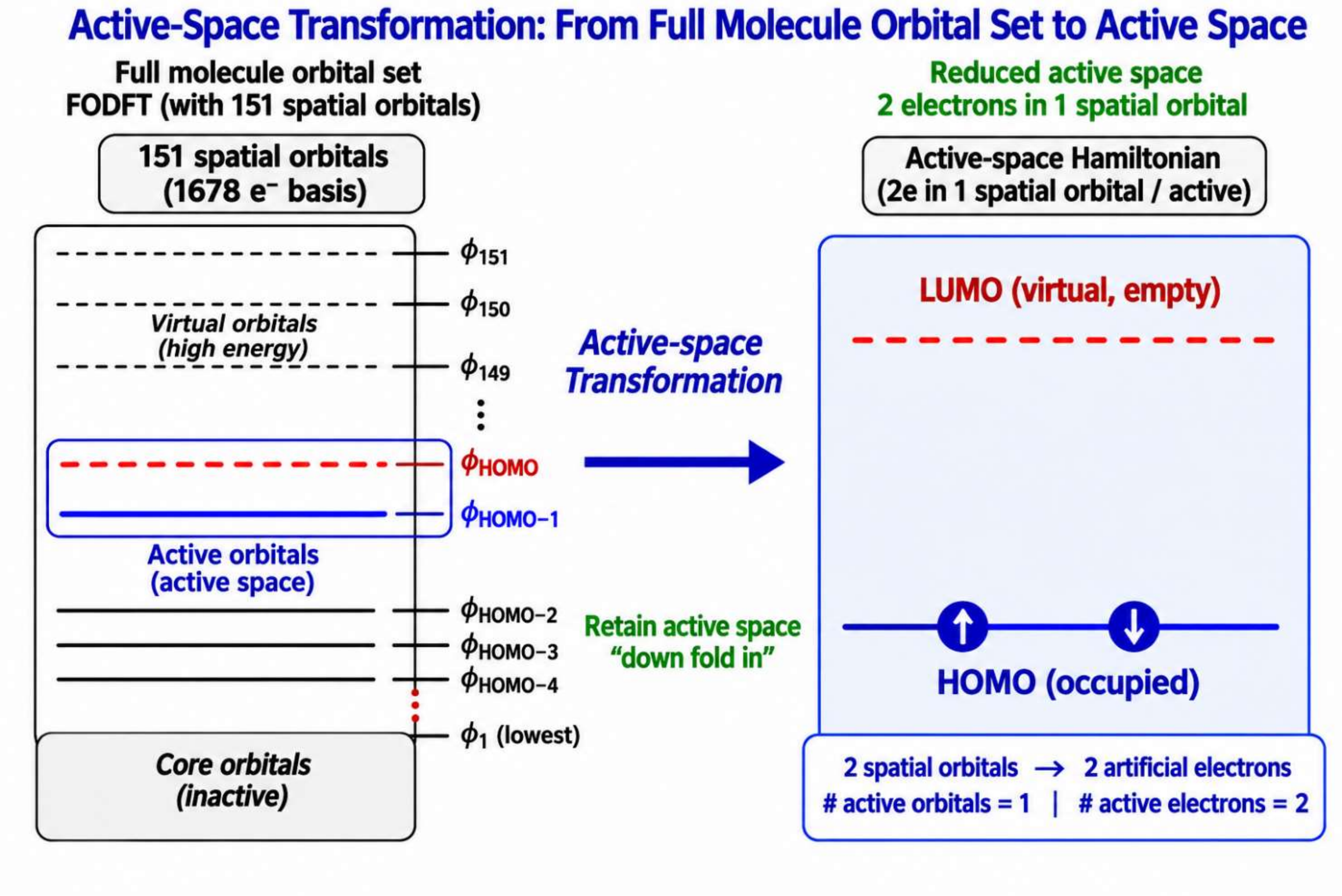

Figure 2. Active-space transformation for the T-BzOx-T D–A–D system (STO-3G). The full 125-spatial-orbital molecular-orbital space is partitioned into frozen core, HOMO/LUMO active orbitals, and frozen virtual orbitals. The reduced active space contains 2 electrons in 2 spatial orbitals (4 spin-orbitals) and is mapped to 2 qubits after Parity mapping and two-qubit symmetry reduction.

## 2.5 Unitary Coupled Cluster Singles and Doubles (UCCSD)

The UCCSD method [36,37,38] is the quantum-computing adaptation of the classical Coupled Cluster theory [39,40]. The UCCSD state is parameterised as:

$$|\Psi_{\mathrm{UCCSD}}(\theta)\rangle = \exp\left(\hat{T} - \hat{T}^{\dagger}\right)|\Phi_0\rangle \tag{2.12}$$

where the anti-Hermitian cluster operator $\hat{T} - \hat{T}^{\dagger}$ ensures unitarity (hence the prefix ‘Unitary’). The cluster operator decomposes into single and double excitation contributions:

$$\hat{T} = \hat{T}_1 + \hat{T}_2 \tag{2.13}$$

$$\hat{T}_1 = \sum_{ia} t_i^a \left( a_a^\dagger a_i - a_i^\dagger a_a \right) \tag{2.14}$$

$$\hat{T}_2 = \frac{1}{4} \sum_{ijab} t_{ij}^{ab} \left( a_a^\dagger a_b^\dagger a_j a_i - \text{h.c.} \right) \tag{2.15}$$

where **i, j** label occupied spin-orbitals (indices below the Fermi level) and **a, b** label virtual (unoccupied) spin-orbitals; $\mathbf{t_i^a}$ and $\mathbf{t_{ij}^{ab}}$ are the real-valued variational parameters (amplitudes) collected into the parameter vector $\theta$; and ‘h.c.’ denotes the Hermitian conjugate. For our (2e,2o) active space, UCCSD has **3 free parameters** after symmetry reduction, corresponding to the three independent single and double excitation amplitudes accessible from the HOMO-LUMO pair.

The anti-Hermitian structure $\exp(\hat{T} - \hat{T}^\dagger)$ ensures the evolved state remains normalised and the transformation is unitary, making it exactly implementable as a quantum circuit. This contrasts with classical CC theory where the non-unitary $\exp(\hat{T})$ is used and the wavefunction norm is not conserved [39,40].

The gradient of the VQE energy with respect to circuit parameter $\theta_k$ can be evaluated using the parameter-shift rule [41]:

$$\frac{\partial E}{\partial \theta_k} = \frac{E(\theta_k + \pi / 2) - E(\theta_k - \pi / 2)}{2} \tag{2.16}$$

where $\theta_k$ is the k-th circuit parameter and $E(\theta_k \pm \pi/2)$ denotes the energy evaluated with that parameter shifted by $\pm\pi/2$. This rule provides exact gradients using only two additional energy evaluations per parameter, making it hardware-compatible [41].

## 2.6 Variational Quantum Eigensolver (VQE)

VQE [11,42] exploits the variational principle of quantum mechanics [43,44] to find the ground-state energy by minimising the energy expectation value:

$$E(\boldsymbol{\theta}) = \frac{\langle \Psi(\boldsymbol{\theta}) | \hat{H} | \Psi(\boldsymbol{\theta}) \rangle}{\langle \Psi(\boldsymbol{\theta}) | \Psi(\boldsymbol{\theta}) \rangle} \tag{2.17}$$

By the variational principle [43], $E(\theta) \geq E_0$ for all $\theta$, where $E_0$ is the true ground-state energy. The VQE algorithm iteratively minimises:

$$E_0 \approx \min_\theta E(\theta) = \min_\theta \langle \Psi(\theta) | \hat{H} | \Psi(\theta) \rangle \tag{2.18}$$

The energy is measured on the quantum device by decomposing the qubit Hamiltonian $H_{qubit}$ into a sum of Pauli strings $P_i \in \{I, X, Y, Z\}^{\otimes n}$ and measuring each string’s expectation value:

$$E(\boldsymbol{\theta}) = \sum_i h_i \langle \Psi(\boldsymbol{\theta}) | P_i | \Psi(\boldsymbol{\theta}) \rangle \tag{2.19}$$

where **$h_i$** are real scalar coefficients obtained from the Parity-mapped Hamiltonian decomposition, and **$P_i \in \{I, X, Y, Z\}^{\otimes n}$** are n-qubit Pauli tensor products. Each expectation value $\langle P_i \rangle$ is measured directly on the quantum device. In this work, the classical optimization of $\theta$ is performed by the **SLSQP (Sequential Least Squares Programming)** algorithm [45] via SciPy, using the Qiskit StatevectorEstimator for exact expectation-value evaluation (statevector simulation, no shot noise). The initial parameters are set to $\theta = 0$, giving $|\Psi(0)\rangle = |\Phi_0\rangle$ (the HF determinant) as the starting configuration.

## 2.7 Fermion-to-Qubit Mapping

The fermionic Hamiltonian (Eq. 2.3) must be transformed to a qubit operator before it can be evaluated on a quantum device. Three principal mappings are in common use [26,46,47].

### 2.7.1 Jordan-Wigner Transformation

The Jordan-Wigner (JW) mapping [46] represents fermionic operators as Pauli string operators, preserving the anti-commutation relations via Z-string phase factors:

$$a_j^\dagger = \left( \prod_{i<j} Z_i \right) \otimes \sigma_j^+, \qquad a_j = \left( \prod_{i<j} Z_i \right) \otimes \sigma_j^- \tag{2.20}$$

where **$Z_i$** is the single-qubit Pauli Z operator acting on qubit i; $\prod_{i<j}$ denotes the tensor product over all qubits with index less than j; $\otimes$ is the tensor product; and **$\sigma^+_j = (X_j - iY_j)/2$** and **$\sigma^-_j = (X_j + iY_j)/2$** are the Pauli raising and lowering operators on qubit j. The Z-string $\prod_{i<j} Z_i$ has Pauli weight O(N), meaning it acts on O(N) qubits and becomes expensive for large systems.

### 2.7.2 Parity Mapping (used in this work)

ParityMapper [26,47] encodes the cumulative parity of occupation numbers $p_k = \sum_{i \leq k} n_i \pmod 2$ in each qubit, rather than the occupation numbers themselves. The parity basis state is:

$$| f_0, f_1, \ldots, f_{n-1} \rangle | p_0, p_1, \ldots, p_{n-1} \rangle \tag{2.21}$$

$$p_k = \sum_{i \leq k} f_i \quad (\text{mod}\, 2) \tag{2.22}$$

This encoding leads to shorter Pauli strings for particle-number-conserving operators (single and double excitations), which form the bulk of the UCCSD cluster operator. Here **$f_k \in \{0,1\}$** is the occupation number of spin-orbital k and **$p_k$** is the cumulative parity up to index k. The creation operator in the parity basis takes the form:

$$a_k^\dagger = \frac{1}{2} X_k \otimes Z_{k-1} \otimes \cdots \otimes Z_0 \tag{2.23}$$

where $X_k$ and $Z_{k-1}, ..., Z_0$ are single-qubit Pauli operators (defined in Eq. 2.25). After the parity transformation, the fixed total particle number N allows an additional **two-qubit symmetry reduction**

**(tapering)** [48]: two qubits whose values are fully determined by particle-number conservation are removed, reducing the qubit count from 4 to **2 for our (2e,2o) active space** (Figure 3).

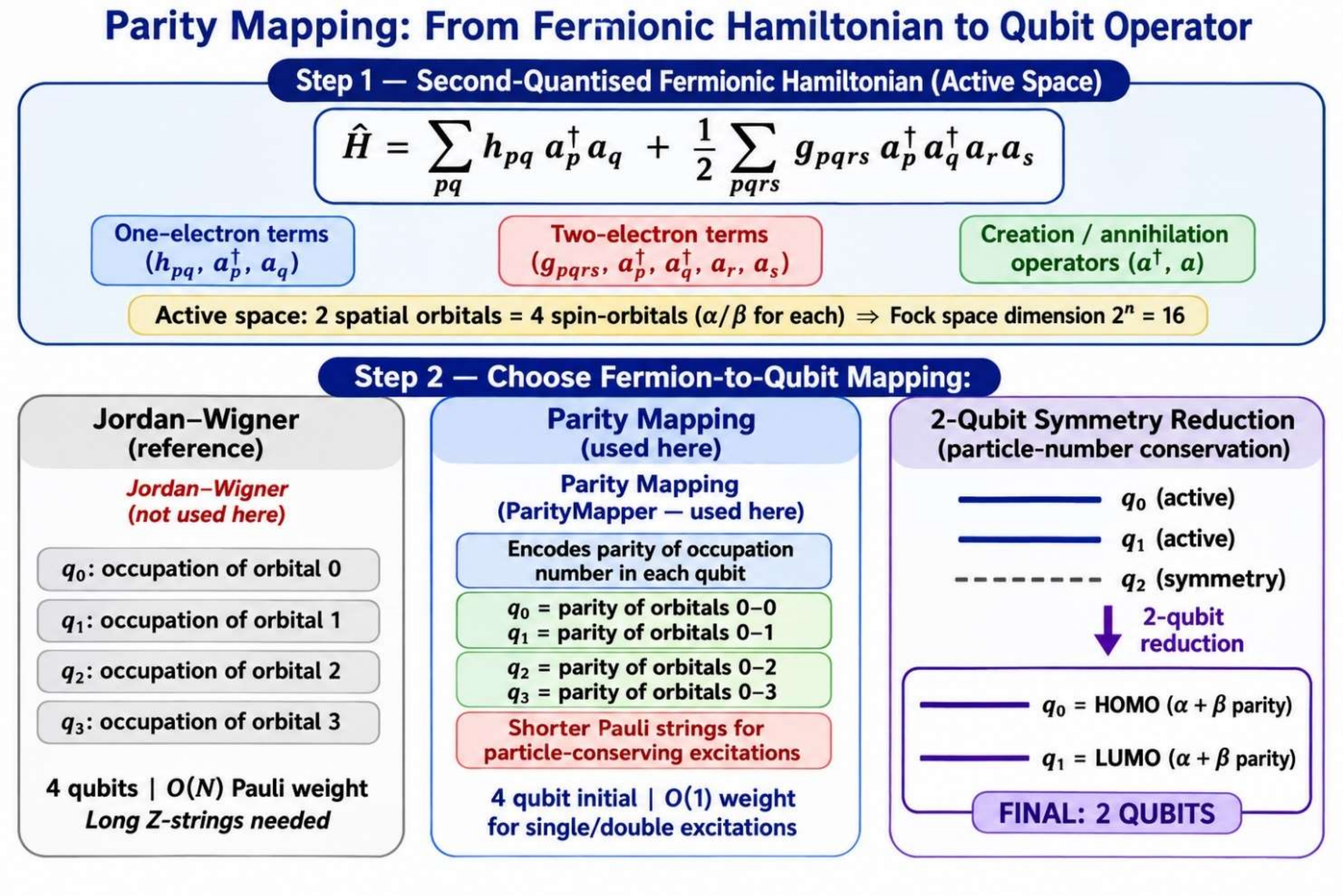

Figure 3. Parity-mapping procedure. The second-quantized fermionic Hamiltonian is transformed to a qubit Hamiltonian using the ParityMapper. The figure compares Jordan–Wigner, Parity, and Bravyi–Kitaev encodings and illustrates the two-qubit symmetry reduction used in this work, which maps four initial active-space qubits to two final qubits.

### 2.7.3 Qubit Hamiltonian

After ParityMapper, the qubit Hamiltonian is expressed as a sum of weighted Pauli operators:

$$a_k^\dagger = \frac{1}{2}(X_k - iY_k) \otimes Z_{k-1} \otimes \cdots \otimes Z_0 \tag{2.24}$$

where the single-qubit Pauli matrices are:

$$H_{\text{qubit}} = \sum_i h_i P_i, \qquad P_i \in \{I, X, Y, Z\}^{\otimes n} \tag{2.25}$$

where $\mathbf{|0\rangle\langle 1|}$ denotes the outer product (ket)(bra), i.e. the operator that maps $|1\rangle \rightarrow |0\rangle$; $i = \sqrt{(-1)}$ is the imaginary unit; and I (the 2×2 identity) completes the four-element Pauli basis. For our 2-qubit Hamiltonian, the operator basis consists of all $4^2 = 16$ tensor products $\{I,X,Y,Z\} \otimes \{I,X,Y,Z\}$, though

many coefficients $h_i$ vanish by symmetry. The measured expectation values $\langle P_i \rangle$ are combined via Eq. 2.19 to yield the energy.

## 2.8 Quantum Equation-of-Motion (qEOM)

The qEOM method [12,49] extends VQE to excited states by solving a generalized eigenvalue problem. It models the n-th excited state as $O\dagger^n|\Psi_0\rangle$ where $O\dagger^n$ is a superposition of excitation operators. The excitation energies $\omega^n$ satisfy the equation-of-motion: The mapping and symmetry-reduction workflow is summarized in Figure 3.

$$\langle \Psi_0 | [O_m, [\hat{H}, O_n^\dagger]] | \Psi_0 \rangle = \omega_n \langle \Psi_0 | [O_m, O_n^\dagger] | \Psi_0 \rangle \tag{2.26}$$

This is equivalently written as a generalised matrix eigenvalue problem:

$$\mathbf{M}\mathbf{x} = \omega \mathbf{Q}\mathbf{x} \tag{2.27}$$

where the Hessian and metric matrices are:

$$M_{mn} = \langle \Psi_0 | [O_m, [\hat{H}, O_n^\dagger]] | \Psi_0 \rangle, \qquad Q_{mn} = \langle \Psi_0 | [O_m, O_n^\dagger] | \Psi_0 \rangle \tag{2.28}$$

where $\mathbf{M_{mn}}$ is the Hessian matrix element (double commutator with $\hat{H}$); $\mathbf{Q_{mn}}$ is the metric (overlap) matrix element (single commutator); $\mathbf{O_m}$, $\mathbf{O_n}$ are excitation operators spanning single and double excitations from the ground state (the same operator pool as UCCSD); $\boldsymbol{\omega_n = E_n - E_0}$ is the n-th excitation energy; and $\mathbf{x}$ is the excitation amplitude eigenvector. All matrix elements are evaluated as expectation values on the VQE ground state $|\Psi_0\rangle$, making qEOM entirely compatible with NISQ devices [12]. Solving Eq. 2.27 yields excitation energies $\omega_n = E_n - E_0$ directly, without explicitly preparing the excited states on the quantum device.

## 2.9 Derived Electronic Properties

### 2.9.1 Ionisation Potential and Electron Affinity

Vertical ionisation potential (IP) and electron affinity (EA) are computed by the $\Delta$SCF (Delta-SCF) method [50,51], which directly evaluates the total energy difference between the neutral molecule and its cation/anion:

$$\mathrm{IP} = \mathrm{E(N-1)} - \mathrm{E(N)} \tag{2.29}$$

$$\mathrm{EA} = \mathrm{E(N)} - \mathrm{E(N+1)} \tag{2.30}$$

where $E(N \pm k)$ denotes the ground-state VQE energy of the k-electron-modified species computed with the same active orbital set as the neutral reference. This orbital-index anchoring is critical: using different orbitals for cation and anion would introduce an unphysical basis inconsistency. The quasiparticle (fundamental) gap is:

$$E_{gap}^{fund} = IP - EA = E(N-1) + E(N+1) - 2E(N) \tag{2.31}$$

### 2.9.2 Exciton Binding Energy

The exciton binding energy $E^b$ quantifies the Coulomb attraction between the photogenerated electron-hole pair [52,53]. It is the difference between the quasiparticle gap (requiring an electron and a hole to be infinitely separated) and the optical gap (where they remain bound):

$$E_b = E_{\text{gap}}^{\text{fund}} - E_{\text{gap}}^{\text{opt}} = (IP - EA) - \omega_1 \tag{2.32}$$

where $\omega_1 = E_1 - E_0$ is the first qEOM excitation energy ($S_0 \rightarrow S_1$ optical gap). Large $E^b$ implies strongly bound excitons that are difficult to dissociate into free charges, which is disadvantageous for OPV efficiency [53]. Organic semiconductors typically exhibit $E^b$ in the range 0.1-1.0 eV in real devices (though our minimal active-space values are larger; see Section 5).

### 2.9.3 Triplet Excitation Energy

The triplet excitation energy $E_t$ is calculated as the energy difference between the lowest spin-triplet state (S=1) and the singlet ground state (S=0), using a spin-unrestricted VQE calculation with the triplet multiplicity:

$$E_T = E(S=1,\, M_s=+1) - E(S=0,\, M_s=0) \tag{2.33}$$

$E_t$ is relevant for understanding the singlet-triplet gap in organic chromophores, which governs triplet-state losses in OPV devices. A small singlet-triplet gap (0394E_ST = $E(S_1) - E_t < 0.1$ eV) also defines the condition for efficient thermally-activated delayed fluorescence (TADF) in related optoelectronic systems [23].

### 2.9.4 Open-Circuit Voltage (Scharber Model)

The open-circuit voltage $V_{oc}$ of an OPV device cannot be directly computed from single-molecule quantum chemistry; it is a device-level quantity that also depends on charge transport, recombination, and interfacial effects [1]. However, the empirical **Scharber model** [54] provides a widely-used estimate based solely on the frontier orbital energies of the donor and acceptor:

$$V_{oc} \approx |\varepsilon_{\text{HOMO}}(D)| - |\varepsilon_{\text{LUMO}}(A)| - 0.3\text{eV} \tag{2.34}$$

where the 0.3 eV empirical offset accounts for the energy lost to exciton binding, charge-transfer state formation, and non-radiative recombination, as fitted across many D-A OPV systems by Scharber et al. [54]. In this work, |E_HOMO(D)| is approximated by IP(D) and |E_LUMO(A)| by |EA(A)|, both computed by ΔSCF VQE (Eqs. 2.29-2.30).

# 3. Computational Methodology

## 3.1 Quantum Computing Pipeline

The complete 6-step pipeline from molecular SMILES to electronic properties is illustrated in Figure 4. Steps 1–3 constitute classical pre-processing; steps 4–6 are the Qiskit quantum-computing steps [31,35]. The workflow is shown schematically in Figure 4.

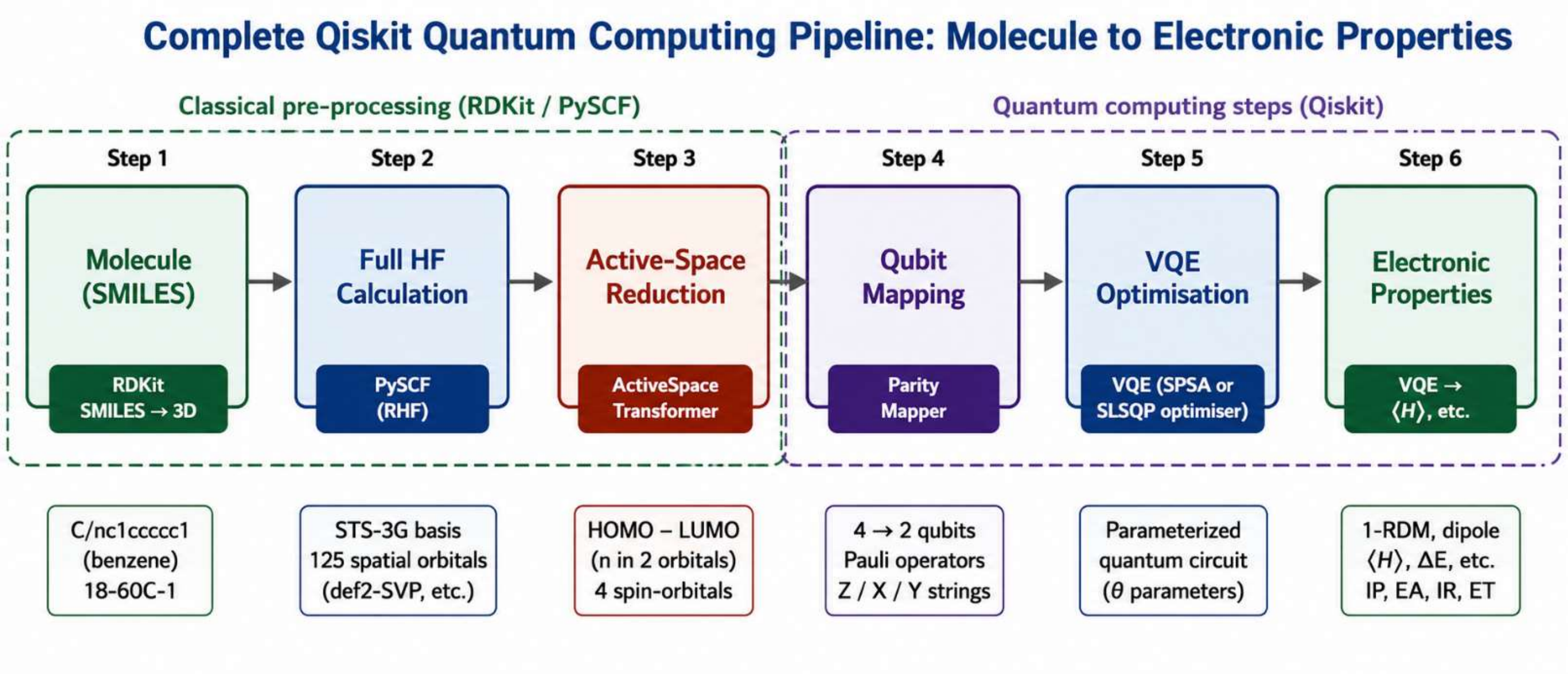

Figure 4. Complete six-step quantum-computing pipeline. Steps 1–3 comprise classical preprocessing: molecular geometry generation with RDKit [27], Hartree–Fock and integral generation with PySCF [31], and active-space construction with Qiskit Nature’s Active Space Transformer [35]. Steps 4–6 comprise fermion-to-qubit mapping with ParityMapper [26], UCCSD-VQE optimization [11,36], and excited-state/property evaluation with qEOM [12].

Molecular geometries were constructed from SMILES strings using **RDKit** [27] (Chem.AddHs, AllChem.EmbedMolecule with randomSeed=42, MMFF94 force-field optimisation); the three molecular systems are shown in Figure 1. The D-A-D complex uses H-terminal thiophenes (bare_h_caps=True) rather than methyl caps to maintain memory usage below 3.9 GB during the AO→MO integral transformation a confirmed constraint of the simulation environment, not a chemical approximation, since the pi-system electronic structure is unaffected by alpha-carbon substituents [24].

## 3.2 Software Stack and Versions

**Table 1.** Software stack for quantum computing simulations.

| Package | Version | Role |
| --- | --- | --- |
| Qiskit Nature | 0.8.0 | Electronic structure, active-space transformation, qubit mapping |
| Qiskit Algorithms | 0.4.0 | VQE and classical eigensolver interfaces |
| PySCF | 2.15.1 | Hartree–Fock reference, AO/MO integrals |
| RDKit | 2026.9.2 | 3D molecular geometry from SMILES and MMFF94 optimization |
| SciPy | version used in qchem environment | SLSQP optimization support |
| NumPy | version used in qchem environment | Classical numerical operations and exact diagonalization |

### 3.3 Active Space and Qubit Count

**Table 2.** Active space specifications and qubit counts for all three molecular systems.

| System | Full orbitals | Active orbs | Active $e^-$ | Spin-orbs | Qubits (after reduction) |
|---|---|---|---|---|---|
| **Donor (P3MT)** | 27 | 2 | 2 | 4 | 2 |
| **Acceptor (BzOx)** | 66 | 2 | 2 | 4 | 2 |
| **D-A-D complex** | 125 | 2 | 2 | 4 | 2 |

The active-space specifications for all systems are given in Table 2. The UCCSD ansatz for a (2e,2o) active space with ParityMapper has **3 variational parameters** (2 single excitations + 1 double excitation in the spin-orbital basis, reduced by symmetry). The HartreeFock initial state has all parameters set to zero: $\theta = (0, 0, 0)$, giving $|\Psi(0)\rangle = |\Phi_0\rangle$ (the HF determinant) as the starting point for SLSQP optimisation [45].

### 3.4 Quantum-vs-Classical Benchmark Protocol

For each molecular system, two solvers are run on the identical qubit-mapped active-space Hamiltonian:

- **VQE (quantum):** UCCSD ansatz, SLSQP optimiser, StatevectorEstimator (exact simulation, no shot noise). Wall-clock time measured from solver instantiation to convergence.
- **Exact (classical):** NumPyMinimumEigensolver via GroundStateEigensolver on the same ParityMapper-mapped qubit Hamiltonian. This is the classically exact answer to the identical reduced problem VQE attempts to solve.

The energy error is defined as $\Delta E = E_VQE - E_exact$, and chemical accuracy is achieved when $|\Delta E| < 1.6$ mHa $\approx 1$ kcal/mol [55,56]. Note that the “classical” baseline here is **not** full-molecule HF/DFT (which is cheaper than VQE at these sizes), but the exact answer to the active-space problem VQE is solving — the correct comparison for a quantum-vs-classical scaling study.

## 4. Results I: Ground-State Energies and VQE Benchmark

### 4.1 VQE Ground-State Energies

Table 3 presents the VQE and classical exact ground-state energies for all three systems at the (2e,2o) active-space level, STO-3G basis. All energies are in Hartree atomic units [25]. The total energies include the frozen-core contribution from the occupied orbitals outside the active space, computed at the HF level and added as a constant shift to the active-space Hamiltonian [33].

**Table 3.** VQE and exact ground-state energies, energy errors, and wall-clock runtimes for the three D-A systems. Active space: (2e, 2o), STO-3G basis, ParityMapper, 2 qubits.

| System | VQE energy (Ha) | Exact energy (Ha) | Error (mHa) | VQE time (s) | Exact time (s) | Qubits |
|---|---|---|---|---|---|---|
| **Donor** | −583.6882883578 | −583.6882885373 | 0.000180 | 0.215 | 0.072 | 2 |
| **Acceptor** | −408.0101648795 | −408.0101648795 | 0.000000 | 0.217 | 0.071 | 2 |
| **D-A-D** | −1495.9184204272 | −1495.9184206578 | 0.000231 | 0.211 | 0.072 | 2 |

All three systems achieve chemical accuracy, as shown in Figure 5. The Acceptor reaches **exactly zero error** (0.000000 mHa), which occurs because at the (2e,2o)/2-qubit level the UCCSD ansatz spans the complete active-space Hilbert space (FCI = UCCSD for a 2-electron problem in 2 orbitals). The Donor and D-A-D complex show finite but negligible errors of 0.000180 mHa and 0.000231 mHa respectively, attributable to floating-point precision in the SLSQP convergence. All values are four to five orders of magnitude below the 1.6 mHa chemical accuracy threshold [55,56].

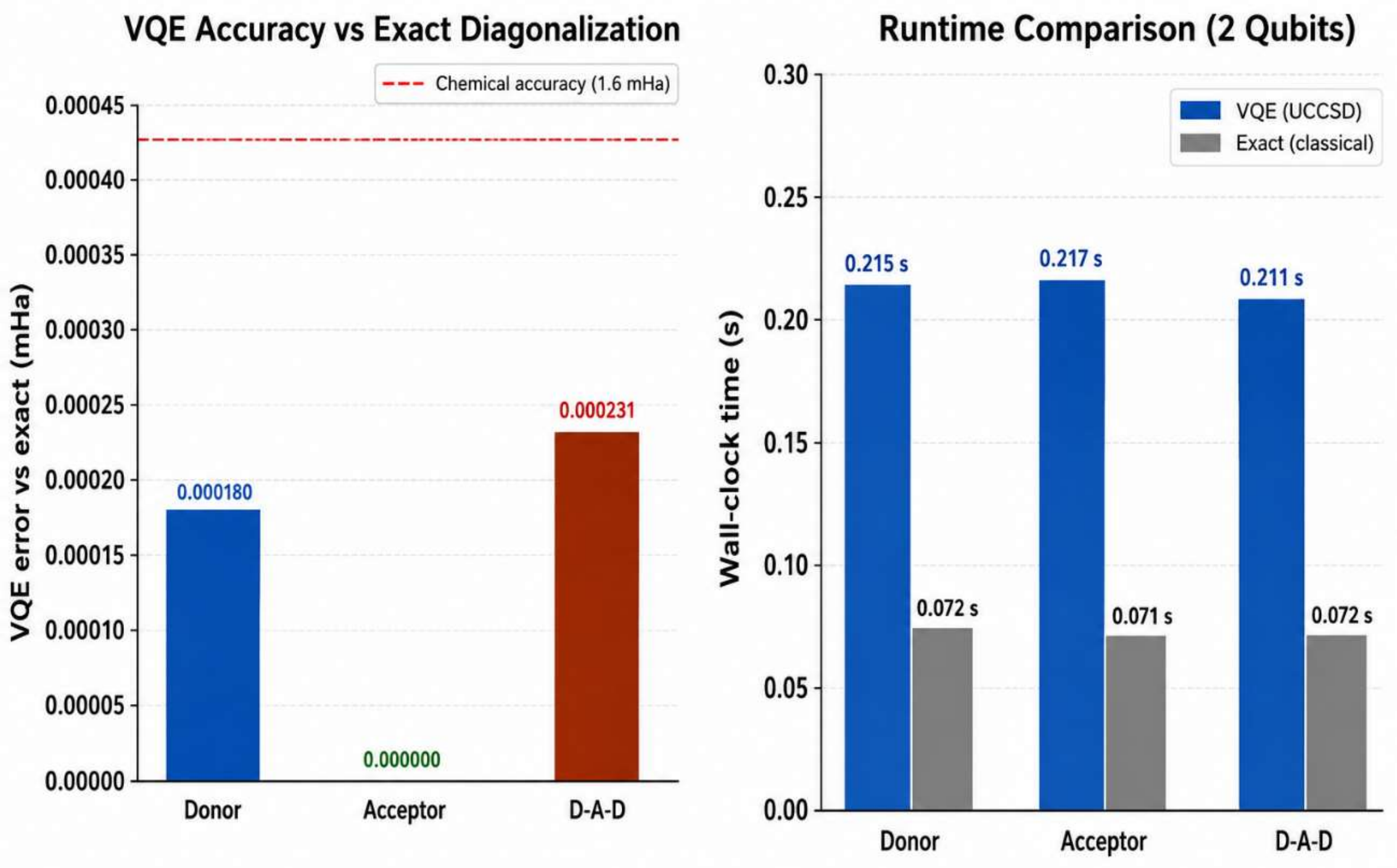

Figure 5. Quantum-versus-classical benchmark. Left: VQE energy error relative to exact diagonalization for the three molecular systems. The dashed line marks the 1.6 mHartree chemical-accuracy threshold [55,56]. Right: wall-clock runtime comparison at two qubits. Classical exact diagonalization is approximately three times faster than VQE for the small problems studied here.

## 4.2 Dipole Moments

The molecular electric dipole moment is an auxiliary observable of the VQE ground state, computed from the dipole integrals stored in the ElectronicStructureProblem and evaluated as an expectation value over the converged VQE wavefunction [35]. Table 4 presents the total dipole magnitudes. The resulting values are listed in Table 4 and compared in Figure 6.

**Table 4.** VQE-computed ground-state dipole moments (Debye) for D, A, and D-A-D systems.

| System | Dipole moment (Debye) |
| --- | --- |
| **Donor (P3MT)** | 0.1420 D |
| **Acceptor (BzOx)** | 3.8936 D |
| **D-A-D complex** | 3.3770 D |

The HOMO/LUMO-based descriptors and ground-state dipole moments are compared in Figure 6. The donor has a small dipole moment (0.1420 D), whereas BzOx and T-BzOx-T are substantially more polar (3.8936 and 3.3770 D, respectively). The D–A–D value is consistent with enhanced donor–acceptor polarization and charge-transfer character, but the dipole moment alone is not sufficient to establish a quantitative ground-state charge-transfer population.

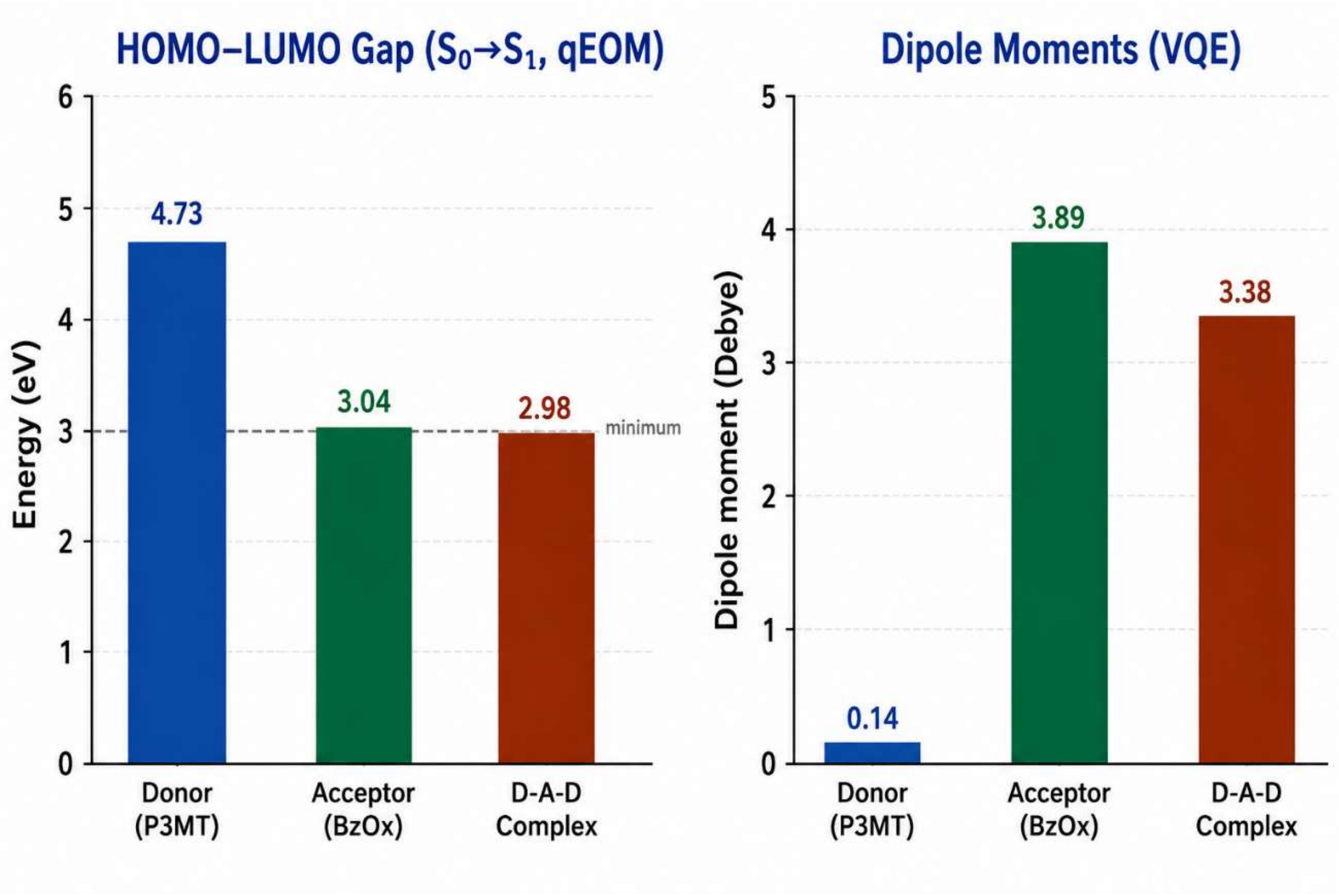

Figure 6. Comparison of the lowest singlet excitation energy ($S_0 \rightarrow S_1$ qEOM transition) and VQE-computed ground-state dipole moment for the donor, acceptor, and D–A–D systems. The systematic decrease in the lowest excitation energy and the larger D–A–D dipole are consistent with enhanced donor–acceptor electronic coupling and polarization.

# 5. Results II: Excited-State Properties and Optical Gaps

## 5.1 qEOM Transition Energies

Table 5 presents the electronic transition energies computed by the qEOM method (Eq. 2.27) for all three molecular systems. Energies are reported relative to the VQE ground state $E_0$, i.e. $\omega^n = E^n - E_0$. Four eigenvalues are obtained per system from the (2e,2o) active-space qEOM, corresponding to the ground state ($S_0$, $\omega_0 = 0$) and three excited states ($S_1$, $S_2$, $S_3$).

**Table 5.** qEOM excited-state transition energies (eV) relative to the VQE ground state. Active space: (2e, 2o), STO-3G, 2 qubits. Conversion: 1 Ha = 27.2114 eV.

| Transition | Donor (eV) | Acceptor (eV) | D-A-D (eV) |
| --- | --- | --- | --- |
| **$S_0 \rightarrow S_0$ (ground)** | 0.0000 | 0.0000 | 0.0000 |
| **$S_0 \rightarrow S_1$ (optical gap)** | 4.7262 | 3.0362 | 2.9778 |
| **$S_0 \rightarrow S_2$** | 9.9709 | 7.2267 | 5.1413 |
| **$S_0 \rightarrow S_3$** | 15.2056 | 10.7639 | 8.9535 |

The qEOM transition energies are plotted in Figure 7. The lowest singlet excitation energy decreases from 4.7262 eV for P3MT to 3.0362 eV for BzOx and 2.9778 eV for T-BzOx-T. The corresponding approximate wavelengths are 262, 408, and 416 nm, respectively, obtained from $\lambda(\text{nm}) = 1239.84/E(\text{eV})$. These values should be interpreted as qEOM excitation-energy positions rather than complete intensity-weighted UV–visible spectra because oscillator strengths were not calculated. The systematic lowering of the lowest excitation energy is consistent with the intended donor–acceptor push–pull electronic coupling [17–21].

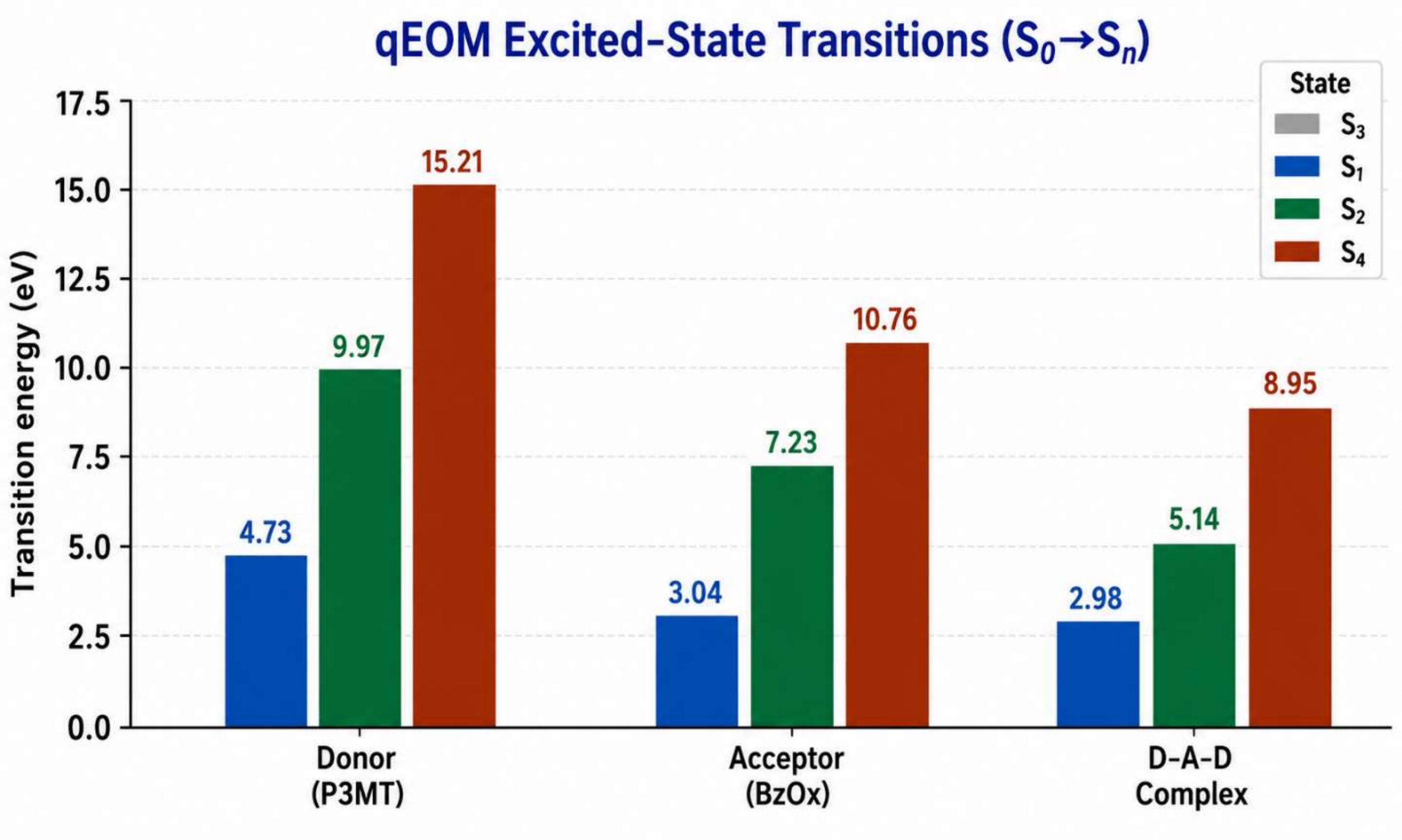

Figure 7. qEOM excitation energies $S_0 \rightarrow S_n$ for the donor, acceptor, and D–A–D systems. The lowest singlet excitation shifts from 4.7262 eV (P3MT) to 2.9778 eV (T-BzOx-T), corresponding to an approximate red shift from 262 to 416 nm. Because oscillator strengths are not reported, the figure represents excitation-energy positions rather than a simulated absorption-intensity spectrum.

## 5.2 Frontier Orbital Energy Level Alignment

Figure 8 presents the frontier-level alignment derived from the ΔSCF VQE ionisation potential and electron affinity. The quantities IP and |EA| are used as energy-level proxies for |E_HOMO| and |E_LUMO|, respectively, in the spirit of Koopmans-type correspondence [32]. This representation is useful for discussing donor–acceptor offsets and the Scharber-model workflow, but the resulting absolute levels should not be interpreted as quantitatively converged molecular orbital energies.

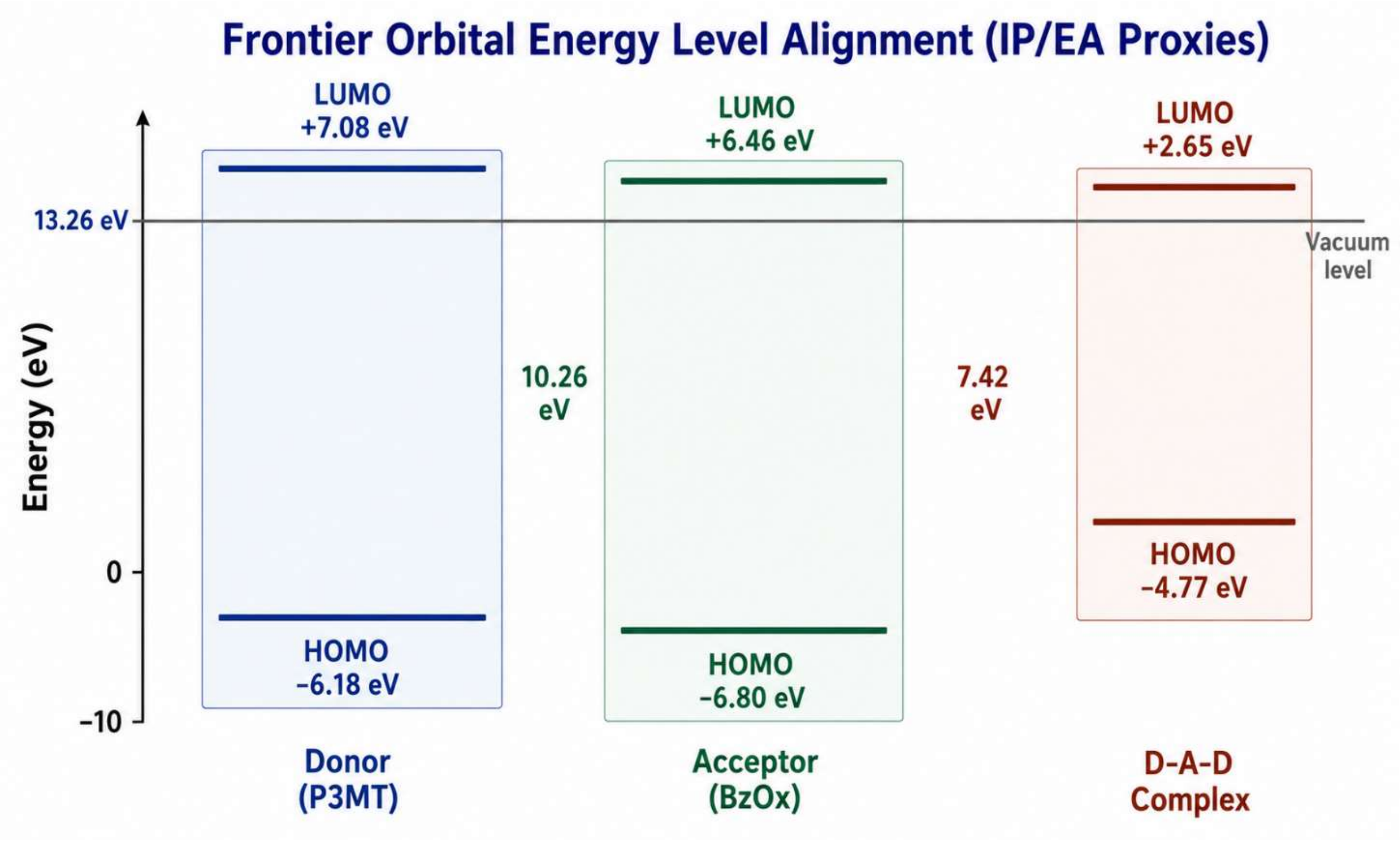

Figure 8. Frontier-level alignment using ΔSCF VQE-computed IP and |EA| as proxies for |E_HOMO| and |E_LUMO|, respectively. Solid lines denote HOMO-like levels and dashed lines denote LUMO-like levels. The D–A–D system has the lowest IP (4.7655 eV) and a reduced fundamental gap (7.4129 eV), consistent with stronger donor–acceptor electronic coupling.

The D-A-D complex shows a sharply lowered IP (4.77 eV vs 6.18/6.80 eV for isolated D/A), reflecting the ease of oxidation in the ICT ground state. The narrowing of the HOMO-LUMO gap in the D-A-D complex is visible as the reduced separation between the solid and dashed lines, with a gap of 7.41 eV at the fundamental level (reduced from 13.26 eV for the donor and 10.26 eV for the acceptor). The corresponding energy-level alignment is shown in Figure 8.

## 5.3 Ionisation Potential, Electron Affinity, and Exciton Binding Energy

The full set of ΔSCF VQE results (IP, EA, fundamental gap) and derived properties ($E^b$, $E_t$) are presented in Table 6 and Figure 9. The ΔSCF calculations use three separate VQE runs per system (neutral, cation, anion), with active-orbital indices anchored to the neutral reference (Section 3.3) to ensure thermodynamic consistency.

**Table 6.** VQE ΔSCF ionisation potential, electron affinity, fundamental gap, exciton binding energy, and triplet excitation energy for all three systems. All values in eV.

| Property (equation) | Donor | Acceptor | D-A-D |
| --- | --- | --- | --- |
| IP = E(N-1)-E(N) (Eq. 2.29) | 6.1834 | 6.8006 | 4.7655 |
| EA = E(N)-E(N+1) (Eq. 2.30) | −7.0806 | −3.4611 | −2.6474 |
| Fundamental gap = IP-EA (Eq. 2.31) | 13.2640 | 10.2618 | 7.4129 |
| Optical gap $S_0 \rightarrow S_1$ $\omega_1$ (Eq. 2.27) | 4.7262 | 3.0362 | 2.9778 |
| Exciton binding descriptor $E^b = (IP - EA) - \omega_1$ (Eq. 2.32) | 8.5379 | 7.2256 | 4.4351 |
| Triplet excitation $E_t = E(S=1) - E(S=0)$ (Eq. 2.33) | 3.8215 | 2.5490 | 2.0171 |

The exciton-binding descriptors obtained here (4.4351–8.5379 eV) are substantially larger than typical experimental estimates for organic semiconductors. This difference reflects the model definition used here: the fundamental gap is obtained from ΔSCF energies of isolated gas-phase molecules, whereas the optical gap comes from a minimal-active-space qEOM calculation. Missing dielectric screening, conformational and intermolecular effects, basis-set flexibility, and dynamic correlation can all contribute to the quantitative discrepancy [52,53]. Accordingly, these values are used primarily as internally consistent molecular descriptors and for trend analysis. The monotonic decrease from P3MT to T-BzOx-T is nevertheless informative within the present model.

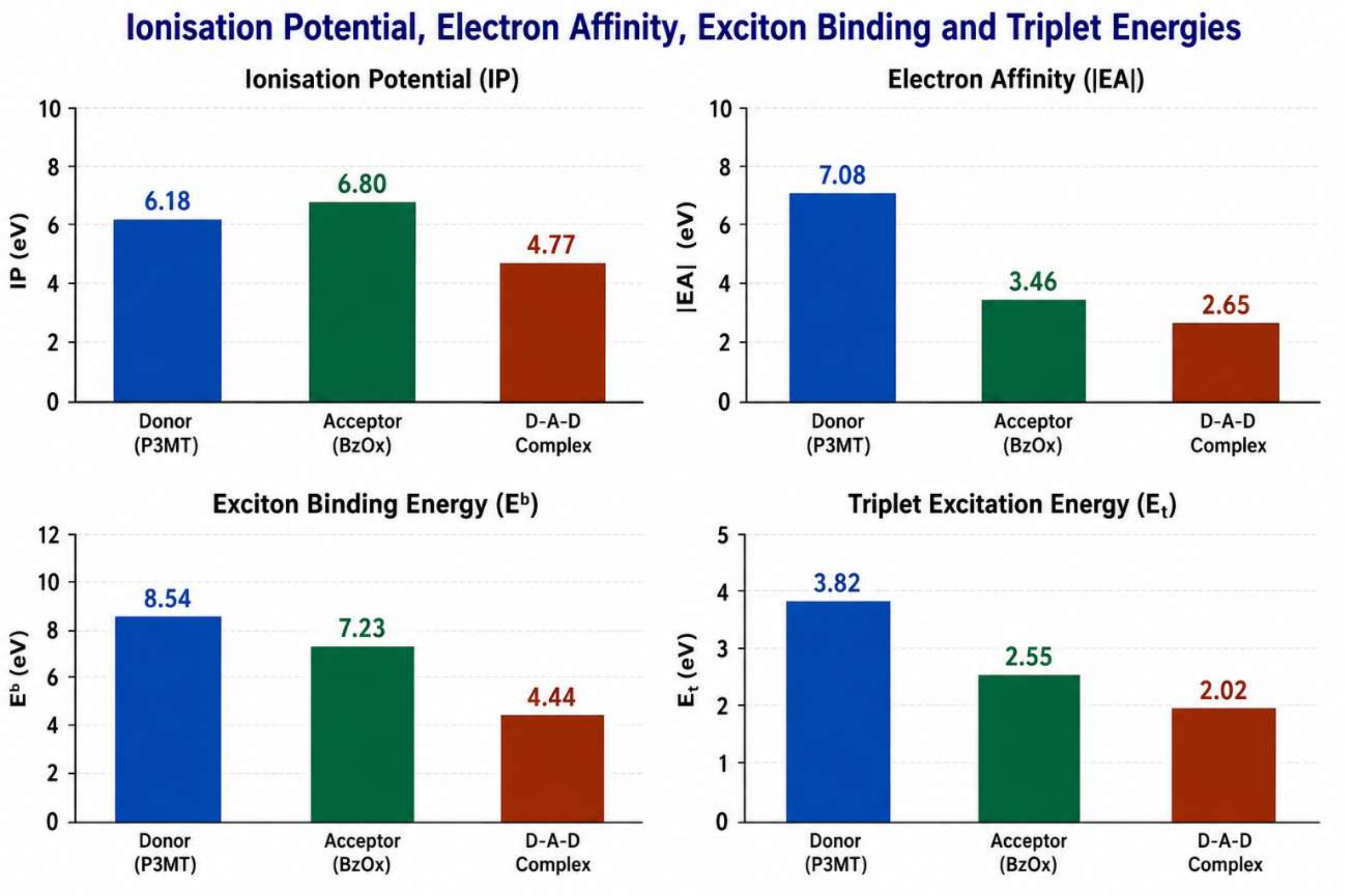

Figure 9. VQE-computed ionisation potential, electron affinity magnitude, fundamental gap, exciton-binding descriptor, and triplet excitation energy. The values decrease overall from the isolated donor/acceptor models to the D–A–D system, illustrating the progressive change in frontier-level energetics produced by donor–acceptor coupling.

## 6. Results III: Open-Circuit Voltage Estimation

The Scharber model [54] (Eq. 2.34 and Figure 10) gives a workflow estimate of $V_{oc}$ from donor and acceptor frontier-level offsets. Using IP(D) = 6.1834 eV and |EA(A)| = 3.4611 eV gives a donor–acceptor offset of 2.7223 eV. Applying the conventional 0.30 eV Scharber loss yields $V_{oc} \approx 2.42$ V.

$$V_{\text{oc}} \approx |E_{\text{HOMO}}(D)| - |E_{\text{LUMO}}(A)| - 0.3 \text{ eV} \tag{6.1}$$

$$V_{\text{oc}} \approx 6.18 - 3.46 - 0.3 = 2.42 \text{ V} \tag{6.2}$$

This estimate must be interpreted with care. First, the STO-3G/active-space IP and EA values are not quantitatively converged. Second, real OPV open-circuit voltage depends on interfacial energetics, recombination, morphology, dielectric environment, and other device-level processes [1,4,5]. Third, the Scharber model is an empirical molecular-level screening relation rather than a complete device model [54]. The present 2.42 V value therefore demonstrates connectivity between quantum-computed molecular descriptors and an OPV screening workflow; it should not be compared directly with experimental device $V_{oc}$ as a prediction of device performance.

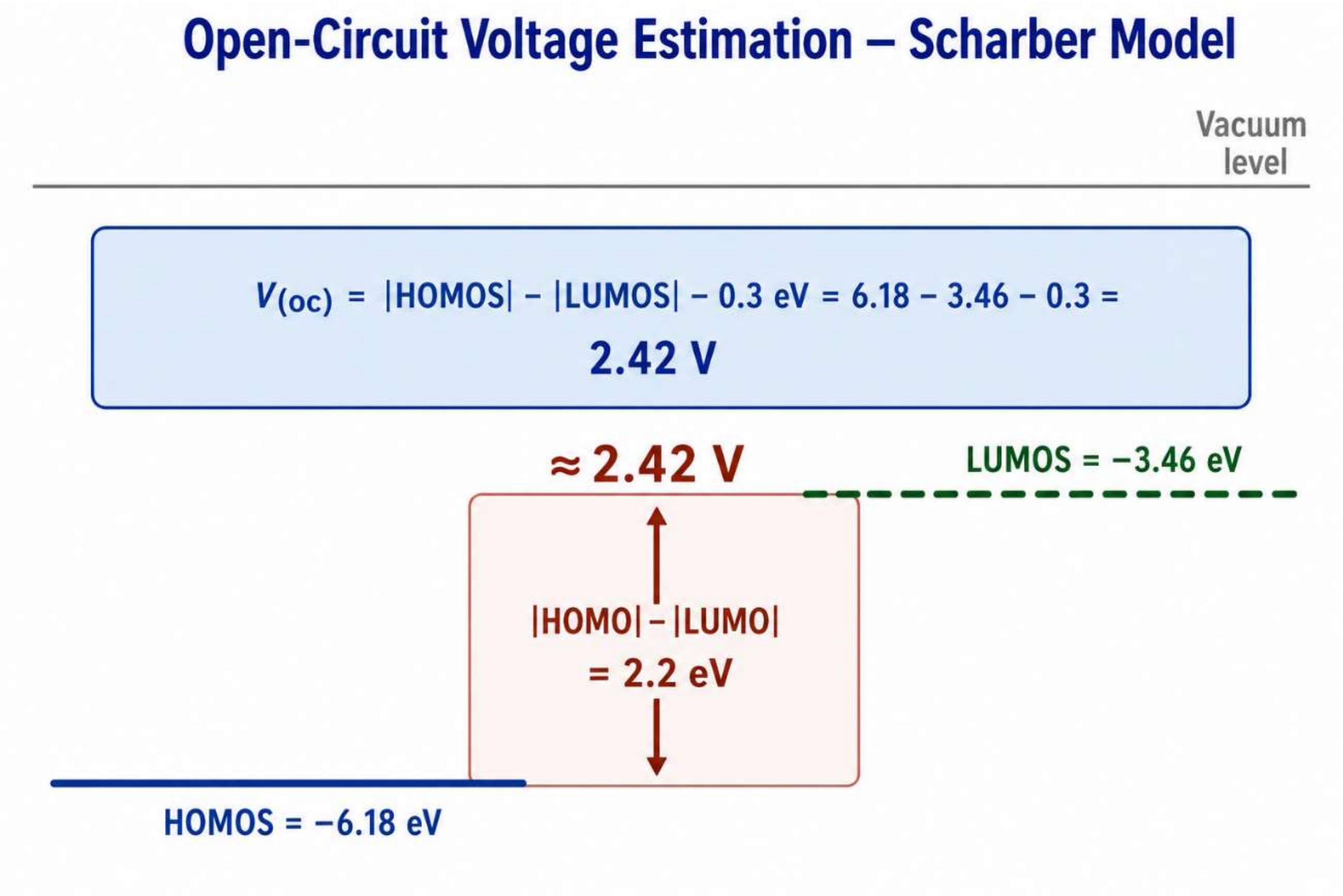

Figure 10. Scharber-model $V_oc$ workflow (Eq. 2.34). The donor HOMO-like level (−6.1834 eV) and acceptor LUMO-like level (−3.4611 eV) are derived from ΔSCF VQE IP and |EA| values. Their offset is 2.7223 eV; after the 0.30 eV empirical loss, the workflow gives $V_oc$ ≈ 2.42 V. The value is a molecular-level screening estimate, not a device-level prediction.

A summary of all computed properties is collected in Table 7 for reference.

**Table 7.** Complete summary of all quantum-computed properties for D, A, and D-A-D systems (Qiskit VQE/qEOM, STO-3G, (2e,2o) active space, 2 qubits, ParityMapper).

| Property | Donor (P3MT) | Acceptor (BzOx) | D-A-D complex |
| --- | --- | --- | --- |
| Ground state energy (Ha) | −583.6883 | −408.0102 | −1495.9184 |
| VQE vs exact error (mHa) | 0.000180 | 0.000000 | 0.000231 |
| Dipole moment (D) | 0.1420 | 3.8936 | 3.3770 |
| $S_0 \rightarrow S_1$ optical gap (eV) | 4.7262 | 3.0362 | 2.9778 |
| $S_0 \rightarrow S_2$ (eV) | 9.9709 | 7.2267 | 5.1413 |
| $S_0 \rightarrow S_3$ (eV) | 15.2056 | 10.7639 | 8.9535 |
| IP (eV) | 6.1834 | 6.8006 | 4.7655 |
| EA (eV) | −7.0806 | −3.4611 | −2.6474 |
| Exciton-binding descriptor $E^b$ (eV) | 13.2640 | 10.2618 | 7.4129 |
| Exciton $E^b$ (eV) | 8.5379 | 7.2256 | 4.4351 |
| Triplet $E_t$ (eV) | 3.8215 | 2.5490 | 2.0171 |
| Estimated $V_oc$ (V) | -- | -- | ≈2.42 (Scharber [54]) |

## 7. Quantum vs Classical Scaling Analysis

### 7.1 Runtime Scaling with Active Space Size

To quantify the current overhead of VQE relative to classical diagonalization as a function of qubit count, the D-A-D complex was additionally calculated with a (4e,4o) active space (6 qubits after Parity reduction) [35,42]. Table 8 summarises the scaling results.

**Table 8.** VQE vs exact diagonalization scaling for the D-A-D complex as a function of active-space size. All times are wall-clock seconds on a single CPU core.

| Active space | Qubits | VQE energy (Ha) | Exact energy (Ha) | Error (mHa) | VQE time (s) | Exact time (s) |
| --- | --- | --- | --- | --- | --- | --- |
| **(2e,2o)** | 2 | −1495.91842043 | −1495.91842066 | 0.000231 | 0.211 | 0.072 |
| **(4e,4o)** | 6 | −1495.92047670 | −1495.92048164 | 0.004939 | 76.4 | 1.04 |

The VQE/exact runtime ratio, plotted in Figure 11, increases from approximately 3× at 2 qubits to approximately 73× at 6 qubits. The VQE energy at (4e,4o) is about 2.0 mHartree lower than at (2e,2o), corresponding to 0.055 eV of additional correlation captured by the enlarged active space. The benchmark therefore illustrates two distinct effects: VQE reproduces the exact answer of the reduced Hamiltonian to high precision, while the current classical exact solver is faster for the small active spaces studied here. These data do not establish a universal qubit threshold for quantum advantage; the crossover depends on Hamiltonian structure, classical algorithms, sparsity, symmetry exploitation, required precision, circuit depth, measurement cost, and hardware noise [8,9,57].

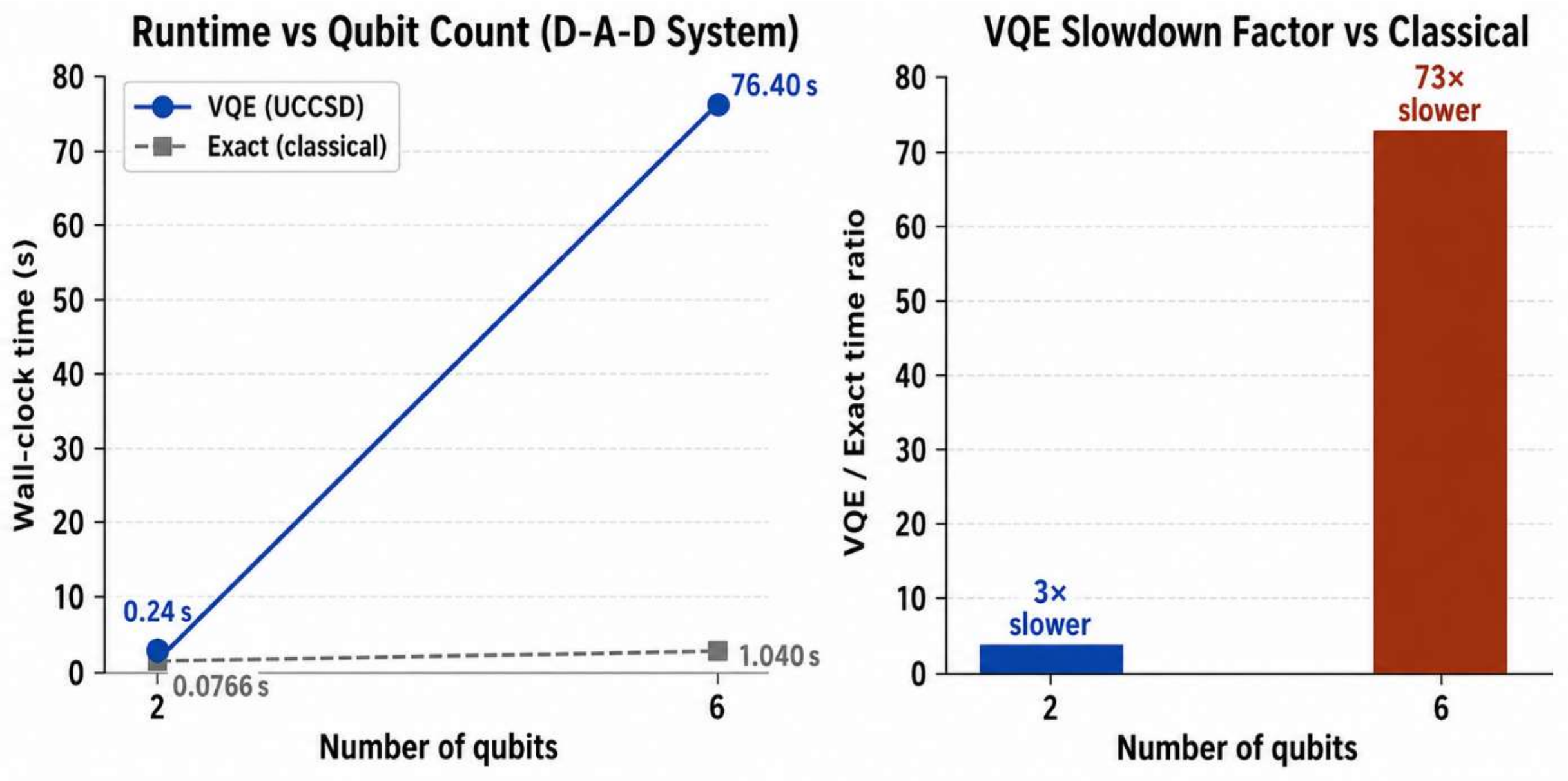

Figure 11. Qubit scaling for the T-BzOx-T D–A–D system. Left: wall-clock runtime versus qubit count for UCCSD-VQE and classical exact diagonalization. Right: VQE/exact slowdown ratio. The ratio increases from approximately 3× at 2 qubits to approximately 73× at 6 qubits. Classical exact diagonalization is faster for the small active spaces investigated here; no fixed qubit count is asserted as the onset of quantum advantage.

### 7.2 Accuracy vs Basis Size

The energy difference between the (2e,2o) and (4e,4o) active-space results (approximately 2.0 mHartree = 0.055 eV) is an estimate of the additional correlation captured by including the HOMO−1/LUMO+1 pair. It should not be interpreted as a rigorous lower or upper bound on the total correlation energy missing from the minimal active space. For quantitatively reliable optical properties, systematic active-space convergence, larger basis sets, and comparison with classical excited-state methods such as TD-DFT, EOM-CC, or multireference approaches will be required. Larger active spaces also increase the qEOM operator space and measurement cost substantially [12,33,34].

The absolute energy discrepancy between the quantum calculation and a state-of-the-art classical benchmark (e.g. CASPT2 [34] or MRCISD [33] with a large basis set) would be substantially larger than the VQE-vs-exact error within the active space. The relevant accuracy metric for a methodology demonstration is the **internal consistency** (VQE reproduces the exact active-space answer), not the comparison with full-molecule high-level classical theory.

## 8. Discussion

### 8.1 Physical Significance of Computed Properties

The systematic D → A → D–A–D trends are internally consistent with the intended donor–acceptor electronic-structure picture [17–21]. The most prominent result is the decrease of the lowest singlet excitation energy from 4.7262 eV in P3MT to 2.9778 eV in T-BzOx-T, a reduction of 1.7484 eV. This shift is consistent with enhanced donor–acceptor coupling and extended π-conjugation. Because the calculation uses a minimal active space and does not provide oscillator strengths, it should be interpreted as a demonstration of excitation-energy trends rather than a quantitatively complete prediction of the absorption spectrum.

The exciton-binding descriptor $E^b$ decreases from 8.5379 eV for P3MT to 7.2256 eV for BzOx and 4.4351 eV for T-BzOx-T. This trend is qualitatively consistent with a more delocalized donor–acceptor electronic structure, but the absolute values are strongly model-dependent because they combine a gas-phase ΔSCF fundamental gap with a minimal-active-space qEOM optical gap. They should therefore not be interpreted as direct predictions of solid-state exciton binding or exciton-dissociation efficiency [52,53].

The D–A–D ground-state dipole moment (3.3770 D) is substantially larger than that of P3MT (0.1420 D). This result is consistent with enhanced donor–acceptor polarization and charge-transfer character in the push–pull chromophore [20,21], but the dipole moment alone does not establish a quantitative charge-transfer population or permanent ground-state ionic character. A more complete analysis would require charge-partitioning or density-based descriptors and, ideally, comparison with higher-level electronic-structure calculations.

The triplet excitation energy decreases from 3.8215 eV for P3MT to 2.0171 eV for T-BzOx-T. The singlet–triplet separation can be defined as $\Delta E_ST = E(S_1) - E(T_1)$. Although this quantity is relevant to triplet formation and to TADF-related molecular design [23], the present work does not claim TADF behavior and does not include spin–orbit coupling. The lower D–A–D ionisation potential (4.7655 eV) relative to P3MT (6.1834 eV) and BzOx (6.8006 eV) indicates that donor–acceptor coupling substantially changes the frontier-level energetics within the present model.

## 8.2 Scope and Limitations of the Present Calculations

A frank assessment of the scope and limitations of the present calculations is essential. The STO-3G minimal basis was selected for computational tractability and for a controlled proof-of-method calculation, but it is not expected to provide quantitatively converged orbital energies, excitation energies, ionisation potentials, or electron affinities for conjugated OPV materials [25]. More flexible polarized basis sets and systematic basis-set convergence would be required for quantitative comparison with experiment.

The (2e,2o) active space captures the frontier HOMO/LUMO interaction but excludes correlation associated with neighboring orbitals such as HOMO−1 and LUMO+1. Expansion to (4e,4o) lowers the T-BzOx-T ground-state energy by approximately 2.0 mHartree (0.055 eV), demonstrating that additional correlation is recovered when the active space is enlarged. This difference is not a rigorous measure of the total missing correlation. Systematic calculations at (6e,6o) and larger active spaces, together with classical benchmarks, are required to determine convergence of both ground- and excited-state properties. The corresponding qEOM problem also becomes substantially more expensive as the excitation-operator space grows [12,33,34].

All calculations describe isolated molecules in the gas phase. Real OPV materials are governed by intermolecular packing, π–π interactions, dielectric screening, conformational disorder, multiple repeat units, interfaces, and energetic disorder [4,5,58]. The present model therefore addresses molecular electronic structure rather than a complete solid-state material. Reorganization energies were not calculated because neutral, cationic, and anionic geometry optimization with VQE gradients was beyond the present implementation. Likewise, short-circuit current density and fill factor cannot be reliably predicted from the present isolated-molecule calculations alone because they depend on the complete device architecture and transport/recombination processes.

## 8.3 Outlook for Quantum Advantage in OPV Molecular Simulation

The present work demonstrates that an end-to-end quantum-computing workflow for OPV molecular characterization can be executed reproducibly at small active-space sizes. The scaling benchmarks show that classical exact diagonalization is faster for the 2- and 6-qubit cases investigated here. No universal qubit threshold for quantum advantage is implied: the crossover between quantum and classical methods is problem-dependent and must be evaluated against the best available classical algorithms and the full cost of quantum state preparation, measurement, error mitigation, and optimization [8,9,57].

For the P3HT/benzoxadiazole-inspired system, a logical next step is to expand the active space toward the $\pi$-valence manifold. Such calculations may require roughly 10–18 qubits for (6e,6o)–(10e,10o) models and substantially more for a larger $\pi$-space. These qubit counts are not, by themselves, evidence of practical quantum advantage; circuit depth, ansatz expressibility, measurement overhead, noise, and qEOM matrix construction must also be considered. Adaptive approaches such as ADAPT-VQE [59], orbital optimization, symmetry exploitation, and more compact active-space Hamiltonians are promising strategies for future studies.

A longer-term objective is to connect quantum-computed molecular descriptors with higher-level materials and device models. The VQE/qEOM quantities obtained here—ground-state energy, lowest excitation energies, IP, EA, and dipole moment—can provide inputs to multiscale workflows, while Scharber-type screening offers a simple first connection to photovoltaic design [4,53,54]. Future work should combine larger quantum active spaces with DFT/TD-DFT or higher-level classical validation, explicit conformational sampling, dielectric/solid-state models, and eventually charge-transport and device simulations.

# 9. Conclusion

This work presents a quantum-computing study of the ground- and excited-state electronic properties of a donor–acceptor OPV molecular model comprising P3MT, benzo[c][1,2,5]oxadiazole, and T-BzOx-T. The workflow combines RDKit molecular construction [27], PySCF Hartree–Fock calculations [31], active-space reduction [35], Parity mapping with symmetry reduction [26,48], UCCSD-VQE optimization [11,36], and qEOM excited-state calculations [12]. The primary (2e,2o) active space contains the HOMO and LUMO and is reduced to two qubits.

The VQE ground-state energies agree with classical exact diagonalization of the same reduced Hamiltonians to within 0.000231 mHartree for the D–A–D system. The lowest singlet excitation energy decreases from 4.7262 eV for P3MT to 2.9778 eV for T-BzOx-T, corresponding to an approximate red shift from 262 to 416 nm. The D–A–D system also shows a larger dipole moment (3.3770 D), lower ionisation potential (4.7655 eV), lower fundamental gap (7.4129 eV), and lower triplet excitation energy (2.0171 eV). These trends are consistent with enhanced donor–acceptor electronic coupling and extended conjugation, while the absolute values remain subject to the limitations of the STO-3G basis, minimal active space, and isolated-molecule model.

Expansion of the T-BzOx-T active space from (2e,2o) to (4e,4o) lowers the ground-state energy by approximately 2.0 mHartree (0.055 eV), showing the importance of active-space convergence.

Runtime benchmarking gives approximately 3× VQE/exact slowdown at 2 qubits and approximately 73× at 6 qubits, so the present calculations demonstrate methodology and scaling behavior rather than quantum advantage. The Scharber workflow produces an estimated $V_oc$ of 2.42 V, which is explicitly treated as a molecular-level screening estimate rather than a device prediction. Overall, the study establishes a reproducible framework for connecting quantum-computed molecular electronic structure with OPV-relevant excited-state and photovoltaic descriptors and provides a clear path toward larger active spaces, higher-quality basis sets, classical validation, and eventually materials- and device-level quantum simulations.

## Declarations

### Funding

The author(s) declare that no funding, grant, or other financial support was received for the preparation of this manuscript.

### Ethics Approval and Consent to Participate

Not applicable. This is a computational research study and does not involve human participants, animals, clinical samples, or identifiable personal data.

### Consent for Publication

Not applicable.

### Clinical Trial Registration

Not applicable. This manuscript does not report the results of a clinical trial.

### Competing Interests

The author(s) declare that they have no known competing financial interests or personal relationships that could have appeared to influence the work reported in this manuscript.

### Data Availability

The numerical results, tables, and figures reported in this manuscript were generated from the computational workflow described in Section 3. The underlying molecular structures, calculation scripts, and additional numerical data are available from the author upon reasonable request, subject to software and environment compatibility.

### Author Contributions

The author conceived the study, designed the computational workflow, performed the quantum-chemistry and quantum-computing calculations, analyzed the results, prepared the figures and tables, wrote the manuscript, revised the manuscript, and approved the final version.

# References

[1] Brabec, C. J., Sariciftci, N. S. & Hummelen, J. C. Plastic solar cells. Adv. Funct. Mater. 11, 15-26 (2001).

[2] Brabec, C. J. et al. Polymer-fullerene bulk-heterojunction solar cells. Adv. Mater. 22, 3839-3856 (2010).

[3] Dennler, G., Scharber, M. C. & Brabec, C. J. Polymer-fullerene bulk-heterojunction solar cells. Adv. Mater. 21, 1323-1338 (2009).

[4] Bredas, J.-L., Norton, J. E., Cornil, J. & Coropceanu, V. Molecular understanding of organic solar cells: the challenges. Acc. Chem. Res. 42, 1691-1699 (2009).

[5] Clarke, T. M. & Durrant, J. R. Charge photogeneration in organic solar cells. Chem. Rev. 110, 6736-6767 (2010).

[6] Dreuw, A. & Head-Gordon, M. Single-reference ab initio methods for the calculation of excited states of large molecules. Chem. Rev. 105, 4009-4037 (2005).

[7] Casida, M. E. Time-dependent density functional response theory for molecules. In Recent Advances in Density Functional Methods. World Scientific (1995).

[8] Cao, Y. et al. Quantum chemistry in the age of quantum computing. Chem. Rev. 119, 10856-10915 (2019).

[9] McArdle, S., Endo, S., Aspuru-Guzik, A., Benjamin, S. C. & Yuan, X. Quantum computational chemistry. Rev. Mod. Phys. 92, 015003 (2020).

[10] Aspuru-Guzik, A., Dutoi, A. D., Love, P. J. & Head-Gordon, M. Simulated quantum computation of molecular energies. Science 309, 1704-1707 (2005).

[11] Peruzzo, A. et al. A variational eigenvalue solver on a photonic quantum processor. Nat. Commun. 5, 4213 (2014).

[12] Ollitrault, P. J. et al. Quantum equation of motion for computing molecular excitation energies on a noisy quantum processor. Phys. Rev. Research 2, 043140 (2020).

[13] McCullough, R. D. The chemistry of conducting polythiophenes. Adv. Mater. 10, 93-116 (1998).

[14] Sirringhaus, H. et al. Two-dimensional charge transport in self-organized, high-mobility conjugated polymers. Nature 401, 685-688 (1999).

[15] Schilinsky, P., Waldauf, C. & Brabec, C. J. Recombination and loss analysis in polythiophene based bulk heterojunction photodetectors. Appl. Phys. Lett. 81, 3885-3887 (2002).

[16] Kim, J. Y. et al. Efficient tandem polymer solar cells fabricated by all-solution processing. Science 317, 222-225 (2007).

[17] Bundgaard, E. & Krebs, F. C. Low band gap polymers for organic photovoltaics. Solar Energy Mater. Solar Cells 91, 954-985 (2007).

[18] Cheng, Y.-J., Yang, S.-H. & Hsu, C.-S. Synthesis of conjugated polymers for organic solar cell applications. Chem. Rev. 109, 5868-5923 (2009).

[19] Facchetti, A. pi-Conjugated polymers for organic electronics and photovoltaic cell applications. Chem. Mater. 23, 733-758 (2011).

[20] Blouin, N., Michaud, A. & Leclerc, M. A low-bandgap poly(2,7-carbazole) derivative for use in high-performance solar cells. Adv. Mater. 19, 2295-2300 (2007).

[21] Zhang, Z.-G. & Wang, J. Structures and properties of conjugated donor-acceptor copolymers for solar cell applications. J. Mater. Chem. 22, 4178-4187 (2012).

[22] Guines, G., Sariciftci, N. S. & Brabec, C. J. Conjugated polymer-based organic solar cells. Chem. Rev. 107, 1324-1338 (2007).

[23] Uoyama, H. et al. Highly efficient organic light-emitting diodes from delayed fluorescence. Nature 492, 234-238 (2012).

[24] Li, G. et al. High-efficiency solution processable polymer photovoltaic cells by self-organization of polymer blends. Nat. Mater. 4, 864-868 (2005).

[25] Cramer, C. J. Essentials of Computational Chemistry: Theories and Models, 2nd ed. Wiley (2004).

[26] Seeley, J. T., Richard, M. J. & Love, P. J. The Bravyi-Kitaev transformation for quantum computation of electronic structure. J. Chem. Phys. 137, 224109 (2012).

[27] RDKit: Open-source cheminformatics software. https://www.rdkit.org (2023).

[28] Born, M. & Oppenheimer, J. R. Zur Quantentheorie der Molekeln. Ann. Phys. 389, 457-484 (1927).

[29] Roos, B. O., Taylor, P. R. & Siegbahn, P. E. M. A complete active space SCF method (CASSCF) using a density matrix formulated super-CI approach. Chem. Phys. 48, 157-173 (1980).

[30] Olsen, J. The CASSCF method: A perspective and commentary. Int. J. Quantum Chem. 111, 3267-3272 (2011).

[31] Sun, Q. et al. PySCF: The Python-based simulations of chemistry framework. WIREs Comput. Mol. Sci. 8, e1340 (2018).

[32] Koopmans, T. Uber die Zuordnung von Wellenfunktionen und Eigenwerten zu den einzelnen Elektronen eines Atoms. Physica 1, 104-113 (1934).

[33] Andersson, K., Malmqvist, P.-A. & Roos, B. O. Second-order perturbation theory with a complete active space self-consistent field reference function. J. Chem. Phys. 96, 1218-1226 (1992).

[34] Serrano-Andres, L. & Roos, B. O. Theoretical study of the absorption and emission spectra of indole in the gas phase and in a solvent. J. Am. Chem. Soc. 118, 185-195 (1996).

[35] Qiskit Nature development team. Qiskit Nature: Quantum chemistry and physics simulations. https://github.com/qiskit-community/qiskit-nature (2023).

[36] Romero, J. et al. Strategies for quantum computing molecular energies using the unitary coupled cluster ansatz. Quantum Sci. Technol. 4, 014008 (2019).

[37] Barkoutsos, P. K. et al. Quantum algorithms for electronic structure calculations: Particle-hole Hamiltonian and optimized wave-function expansions. Phys. Rev. A 98, 022322 (2018).

[38] Sokolov, I. O. et al. Quantum orbital-optimized unitary coupled cluster methods in the strongly correlated regime. J. Chem. Phys. 152, 124107 (2020).

[39] Bartlett, R. J. & Musial, M. Coupled-cluster theory in quantum chemistry. Rev. Mod. Phys. 79, 291-352 (2007).

[40] Taube, A. G. & Bartlett, R. J. New perspectives on unitary coupled-cluster theory. Int. J. Quantum Chem. 106, 3393-3401 (2006).

[41] Li, J. et al. Hybrid quantum-classical approach to correlated materials. Phys. Rev. X 7, 021021 (2017).

[42] McClean, J. R. et al. The theory of variational hybrid quantum-classical algorithms. New J. Phys. 18, 023023 (2016).

[43] Ritz, W. Uber eine neue Methode zur Losung gewisser Variationsprobleme der mathematischen Physik. J. Reine Angew. Math. 135, 1-61 (1909).

[44] MacDonald, J. K. L. Successive approximations by the Rayleigh-Ritz variation method. Phys. Rev. 43, 830-833 (1933).

[45] Kraft, D. A software package for sequential quadratic programming. Tech. Rep. DFVLR-FB 88-28, DLR, Oberpfaffenhofen (1988).

[46] Jordan, P. & Wigner, E. Uber das Paulische Aquivalenzverbot. Z. Phys. 47, 631-651 (1928).

[47] Bravyi, S. B. & Kitaev, A. Yu. Fermionic quantum computation. Ann. Phys. 298, 210-226 (2002).

[48] Bravyi, S., Gambetta, J. M., Mezzacapo, A. & Temme, K. Tapering off qubits to simulate fermionic Hamiltonians. arXiv:1701.08213 (2017).

[49] Ollitrault, P. J. et al. Non-unitary operations for ground-state calculations in near-term quantum computers. PRX Quantum 2, 010343 (2021).

[50] Janak, J. F. Proof that dE/dn_i = epsilon_i in density-functional theory. Phys. Rev. B 18, 7165-7168 (1978).

[51] Perdew, J. P. et al. Density-functional theory for fractional particle number: Derivative discontinuities of the energy. Phys. Rev. Lett. 49, 1691-1694 (1982).

[52] Coropceanu, V. et al. Charge transport in organic semiconductors. Chem. Rev. 107, 926-952 (2007).

[53] Forrest, S. R. Organic Electronics: Foundations to Applications. Oxford University Press (2020).

[54] Scharber, M. C. et al. Design rules for donors in bulk-heterojunction solar cells towards 10% energy-conversion efficiency. Adv. Mater. 18, 789-794 (2006).

[55] Pople, J. A. Quantum chemical models (Nobel lecture). Angew. Chem. Int. Ed. 38, 1894-1902 (1999).

[56] Helgaker, T., Jorgensen, P. & Olsen, J. Molecular Electronic-Structure Theory. John Wiley & Sons (2000).

[57] Wecker, D. et al. Progress towards practical quantum advantage in quantum chemistry. Phys. Rev. A 92, 042303 (2015).

[58] Marcus, R. A. Electron transfer reactions in chemistry: Theory and experiment (Nobel lecture). Rev. Mod. Phys. 65, 599-610 (1993).

[59] Grimsley, H. R. et al. An adaptive variational algorithm for exact molecular simulations on a quantum computer. Nat. Commun. 10, 3007 (2019).

[60] Arute, F. et al. Quantum supremacy using a programmable superconducting processor. Nature 574, 505-510 (2019).

[61] O'Malley, P. J. J. et al. Scalable quantum simulation of molecular energies. Phys. Rev. X 6, 031007 (2016).

[62] Kandala, A. et al. Hardware-efficient variational quantum eigensolver for small molecules and quantum magnets. Nature 549, 242-246 (2017).